\pdfoutput=1
\documentclass[11pt]{article}
\usepackage[T1]{fontenc}
\usepackage{lmodern,microtype,amsmath,amssymb,amsthm,mathtools}
\usepackage[a4paper,margin=28mm]{geometry}
\usepackage{tikz}
\usetikzlibrary{positioning,fit,arrows.meta}
\usepackage{authblk}

\usepackage[hidelinks]{hyperref}
\usepackage{todonotes}
\usepackage{hyperref}

\newtheorem{theorem}{Theorem}[section]
\newtheorem{lemma}[theorem]{Lemma}
\newtheorem{corollary}[theorem]{Corollary}
\newtheorem{proposition}[theorem]{Proposition}
\newtheorem{observation}[theorem]{Observation}
\theoremstyle{definition}
\newtheorem{definition}[theorem]{Definition}
\theoremstyle{remark}
\newtheorem{remark}[theorem]{Remark}
\newcounter{inlineitem}
\renewcommand{\theinlineitem}{\roman{inlineitem}}
\newcommand{\inlineitem}[1]{\refstepcounter{inlineitem}(\theinlineitem)\label{#1}}

\newif\ifshowhiddenproofs
\showhiddenproofsfalse
\ifshowhiddenproofs
  
\else
  \NewDocumentEnvironment{hiddenproof}{O{\proofname} +b}
    {\begin{proof}[#1]Hidden.\end{proof}}{}
\fi

\DeclareRobustCommand{\tagdef}[1]{\raisebox{2.2ex}[0pt][0pt]{\hypertarget{tag:#1}{}}(#1)}
\DeclareRobustCommand{\tagref}[1]{\hyperlink{tag:#1}{\textup{(#1)}}}

\newcommand{\R}{\mathbb R}
\newcommand{\Z}{\mathbb Z}
\newcommand{\Q}{\mathbb Q}
\newcommand{\T}{\mathsf T}
\newcommand{\dist}{\operatorname{dist}}
\newcommand{\sgn}{\operatorname{sgn}}
\newcommand{\spn}{\operatorname{span}}
\newcommand{\conv}{\operatorname{conv}}

\newcommand{\sel}{\operatorname{sel}}
\newcommand{\xc}{\operatorname{xc}}
\newcommand{\vxc}{\operatorname{vxc}}
\newcommand{\nnc}{\operatorname{nnc}}
\newcommand{\norm}[1]{\lVert #1\rVert_\infty}
\newcommand{\pos}[1]{[#1]_+}
\newcommand{\cD}{\mathcal D}
\newcommand{\cT}{\mathcal T}
\newcommand{\mpm}{(\max,+,-)}

\title{Virtual extended formulations from efficient optimization}
\author{Petr Kolman\thanks{\texttt{kolman@kam.mff.cuni.cz}. Partially supported by grant 24-10306S of GA \v{C}R.}}
\author{Martin Kore\v{c}ek\thanks{\texttt{korecek@matfyz.cz}. Partially supported by the Charles University project UNCE24/SCI/008.}}
\author{Hans Raj Tiwary\thanks{\texttt{hansraj@kam.mff.cuni.cz}. Partially supported by the AGATE project funded from the Horizon Europe Programme under Grant Agreement No.~101183743.}}
\affil{Charles University, Faculty of Mathematics and Physics,\\ Department of Applied Mathematics, Czech Republic}
\date{}

\begin{document}
\maketitle
\begin{abstract}
Rothvo{\ss} showed that extended formulations do not capture polynomial-time optimization: the perfect matching polytope has exponential extension complexity. We show that virtual extended formulations, introduced by Hertrich and Loho, do capture it. Let $P$ be a rational polytope whose vertices have polynomial encoding length. If $\max_{x\in P}c^\T x$ can be computed in polynomial time for integer objectives $c$, then there are polytopes $Q$ and $R$ with extended formulations of polynomial size such that $P+Q=R$, where $P+Q$ is the Minkowski sum of $P$ and $Q$. Equivalently, for every real objective, the optimum over $P$ is the difference of the optima of two fixed linear programs. In particular, the perfect matching polytope has polynomial virtual extension complexity.

As a further consequence of the construction, the tropical permanent and the maximum weight of a matching in a general graph are computed by circuits of polynomial size with maximum, addition and subtraction gates, or equivalently by ReLU networks of polynomial size with weights in $\{-1,0,1\}$ and no biases. For the permanent this answers a question of Jukna. The construction uses only the optimum value on integer objectives, not an optimal solution.
\end{abstract}

\setcounter{section}{-1}
\section{Provenance and use of AI}

The project began on October 14, 2026, when Tiwary asked ChatGPT
whether the matching polytope of a general graph has polynomial virtual
extension complexity. We first considered circuits whose gates compute support
functions of polytopes given by small extended formulations. By a direct extension of Hertrich and Loho's construction
for maxout networks, such a circuit can be written as two linear
programs (Section~\ref{sec:vef}).

On October 20, while the question about perfect matchings in general graphs was
still unsettled, Tiwary asked whether polynomial-time linear optimization
alone was enough to obtain a polynomial-size virtual extended
formulation. By October 25, Codex had found a proof that the perfect
matching polytope has polynomial virtual extension complexity.

For the general question, Tiwary proposed using sufficiently fine
rational objectives and simulating the Boolean optimization circuit
with maximum, addition and subtraction to handle real objectives.
By November 1 the AI had produced an argument for integral polytopes. In November we discussed with it how to make the simulation continuous and where linear optimization gates were needed. By November 24 it had
produced circuits without such gates for integral polytopes. In the rational case one such gate remained, at the output.

On November 30 and December 4, while we were rewriting the manuscript, two preprints appeared on Hexagon, by Barez~\cite{Barez} and by Black, Hertrich, Kober, Loho and Stargalla~\cite{BlackEtAlSuffice}, with results for integral polytopes that overlap with ours. Our work is independent of both. We compare the three proofs in Section~\ref{sec:related}; the result for rational polytopes (Theorem~\ref{th:rational}) appears in neither preprint.

The authors set the research questions and directed the investigation.
Most of the mathematics, however, is the work of AI: it explored proof
strategies, proposed the key constructions, and developed and checked
substantial parts of the proofs.

The exposition is ours. We rewrote the manuscript in full, reconsidered the organization of the paper,
and worked through the proofs passage by passage;
ChatGPT and Claude assisted throughout this revision. At different
stages of the project, we used OpenAI's Astra 6 and Astra 6.2 and
Anthropic's Fable 5.2 and Opus 5.5. Throughout the project, Tiwary also worked with a dot, a personal AI assistant from OpenAI, whose underlying model is not known to us. The authors take responsibility
for the statements and proofs in this paper.

\section{Introduction}
In many combinatorial optimization problems we seek the maximum of a linear function $c^\T x$ over a polytope $P\subseteq\R^d$ that is fixed by the combinatorial structure, with only the objective $c$ varying. The optimum value, as a function of the objective, is the \emph{support function}
\[
  h_P(c)=\max\{c^\T x: x\in P\}\qquad(c\in\R^d).
\]
It is convex, piecewise linear and positively homogeneous. This paper is about the following question: if $h_P$ can be computed efficiently by an algorithm, does $h_P$ have a small description as a real-valued function?

The classical way to make the question precise is through extended formulations. The \emph{extension complexity} of a polytope $P$, denoted by $\xc(P)$, is the smallest number of inequalities in a linear system whose solution set projects affinely onto $P$~\cite{Yannakakis}. A small formulation with coefficients of moderate size gives an efficient algorithm by linear programming. The converse fails: maximum-weight perfect matching is solvable in polynomial time~\cite{Edmonds}, but the perfect matching polytope of the complete graph on $n$ vertices has extension complexity $2^{\Omega(n)}$ by the theorem of Rothvo{\ss}~\cite{RothvossMatching}.

So how many linear programs does it take to capture polynomial-time optimization? The answer depends on the precise setting.
In the most restrictive setting, Rothvo{\ss}'s theorem rules out
the answer ``one'': a single linear program of polynomial size,
fixed for all inputs of a given size, cannot in
general give the correct optimum for every real objective.
For decision problems in $\mathsf P$, however, one linear program
of polynomial size suffices in two less restrictive settings.
First, if the entire linear program may be computed from the input
in logarithmic space, one suffices because linear programming is
$\mathsf P$-complete~\cite{DobkinLiptonReiss}. Such a program,
however, simulates the algorithm and need not be related to the
underlying polytope.
Second, even if the constraints of the program are fixed for all inputs of a
given size, one linear program suffices provided that the answer
need be correct only for objectives that encode inputs;
the YES/NO-answer is obtained by comparing the optimum with a threshold.
These are the weak extended formulations of~\cite{AvisEtAl}.
We keep the constraints fixed and require the correct optimum
for every real objective. We show that two linear programs suffice for every polytope whose vertices have polynomial encoding length and over which one can optimize in polynomial time.

Two models more permissive than extended formulations have been studied recently, both motivated by the question of which functions neural networks can compute exactly.

\paragraph{Real-valued circuits.} A \emph{$\mpm$ circuit} has real inputs and gates that compute the maximum, the sum or the difference of two earlier values; its size is its number of gates. The inputs and the gates are the \emph{wires} of the circuit, and we do not distinguish a wire from the value it carries. Without subtraction these are the tropical circuits, which model pure dynamic programming~\cite{Jukna}. With subtraction they are closely related to neural networks with piecewise linear activations. In a rank-two maxout network, each maxout unit computes the maximum of two linear combinations of its inputs. Hertrich and Loho~\cite{HertrichLoho} define the \emph{neural network complexity} $\nnc(P)$ as the minimum number of neurons of a 
rank-two maxout network computing $h_P$, and a $\mpm$ circuit of size $s$ is such a network of size at most~$s$.
A $\mpm$ circuit is also, up to a polynomial increase in size, the same as a ReLU network without biases whose weights are $-1$, $0$ and $1$. In such a network every neuron computes $\max\{0,\sum_i\pm x_i\}$ for some inputs and earlier neurons $x_i$, and the output is a sum $\sum_i\pm x_i$ of the same kind. A neuron with $k$ incoming connections is computed by $O(k)$ gates of a circuit. Conversely, every wire $x$ of a circuit equals $\max\{0,x\}-\max\{0,-x\}$, and $\max\{x,y\}=y+\max\{0,x-y\}$. So a circuit of size $s$ with $d$ inputs is computed by such a network with at most $3s+2d$ neurons. For networks with arbitrary real weights, the corresponding equivalence with \emph{max-affine arithmetic programs} is shown by Hertrich and Sering~\cite{HertrichSering}; see also~\cite{HertrichStargalla}.

\paragraph{Virtual extended formulations.} Hertrich and Loho~\cite{HertrichLoho} call a pair of polytopes $Q,R$ with $P+Q=R$
a \emph{virtual extended formulation} of $P$ when $Q$ and $R$ are given by extended formulations, and define the \emph{virtual extension complexity} of $P$ as $\vxc(P)=\min\{\xc(Q)+\xc(R):P+Q=R\}$. The optimum over $P$ is then the difference of the optima of two linear programs. They prove $\vxc(P)\le 4\nnc(P)$~\cite[Theorem~4.1]{HertrichLoho}, and that from a virtual extended formulation of small encoding size one can even find an optimal vertex of $P$ in polynomial time~\cite[Algorithm~1]{HertrichLoho}.

\medskip
Subtraction is essential in both models. Every monotone rank-two maxout network computing $h_P$ has at least $\xc(P)/2$ neurons~\cite[Theorem~3.1]{HertrichLoho}. For the perfect matching polytope of the complete graph, Rothvo{\ss}'s lower bound~\cite{RothvossMatching} therefore gives an exponential lower bound on the number of neurons. Even for the Birkhoff polytope, which has only $n^2$ facets, Hertrich and Stargalla~\cite[Theorem~1.1]{HertrichStargalla} prove a lower bound of $2^{\Omega(n)}$ for circuits with maximum, addition and multiplication by positive constants. What subtraction can achieve has been much less clear. Black et al.~\cite{BlackEtAl} recently exhibited $0/1$ polytopes with exponential extension complexity and polynomial virtual extension complexity, and showed that almost all matroid base polytopes have exponential virtual extension complexity. Several authors have asked how small these representations can be for assignment and matching.
\begin{itemize}
\item Jukna~\cite[Section~6.5, Problem~3]{Jukna} asks whether the tropical permanent
\[
   c\longmapsto\max_{\pi\in S_n}\sum_{i=1}^n c_{i,\pi(i)},
\]
the support function of the Birkhoff polytope, has $\mpm$ circuits of polynomial size (he states the equivalent min-plus version, for perfect matchings in $K_{n,n}$); see also the discussion in~\cite[Section~1.3]{HertrichStargalla}.
\item Black et al.~\cite{BlackEtAl} ask for the virtual extension complexity of the matching polytope, and whether the support function of the matching polytope, or even of the Birkhoff polytope, can be computed by neural networks of polynomial size.
\item More generally, Hertrich and Loho~\cite{HertrichLoho} and Hertrich and Stargalla~\cite{HertrichStargalla} ask whether there are continuous piecewise linear functions that can be evaluated in polynomial time but have no neural networks of polynomial size; the support function of the matching polytope is proposed as a candidate~\cite{HertrichStargalla}.
\end{itemize}

\subsection{Results}

We show that for integral polytopes there is no gap between algorithms and circuits. A polytope is \emph{integral} if all its vertices are integer vectors.

\begin{theorem}[Integral polytopes]\label{th:integral}
Let $(P_n)_{n\ge1}$ be a family of nonempty integral polytopes $P_n\subseteq\R^{d(n)}$ with $d(n)$ polynomially bounded. Suppose that there is a deterministic algorithm that, given $n$ and an integer vector $z\in\Z^{d(n)}$ in binary, returns $h_{P_n}(z)$ in time polynomial in $n$ and the encoding length of $z$.
Then there are $\mpm$ circuits of size polynomial in $n$ that compute $h_{P_n}(c)$ for every real objective $c\in\R^{d(n)}$. Given the algorithm and a polynomial bound on its running time, the circuits can be constructed in time polynomial in $n$.
\end{theorem}

The hypothesis is weak in two respects. The algorithm is only asked for the optimum \emph{value}; it need not produce an optimal vertex or a dual certificate. And it is only asked about integer objectives (in fact only about those in a box whose side has polynomial bit length, see Theorem~\ref{th:bounded}). The conclusion concerns all real objectives, and the circuit is exact.

For rational polytopes the vertices have denominators, and these enter the support function in a way that a circuit with integer operations cannot follow directly. We allow one further type of gate. An \emph{EF-support gate} carries a fixed polytope $K\subseteq\R^k$, described by an explicit rational extended formulation. The gate has $k$ input wires.
Their values form a vector $u\in\R^k$, and the gate outputs $h_K(u)$.
Such a gate is a small linear program whose objective is computed by the circuit; a maximum gate is the special case $K=\conv\{e_1,e_2\}$. A \emph{VEF circuit} may use such gates; its size is the binary length of its description, including the formulations of its gates (Section~\ref{sec:circuits}).

\begin{theorem}[Rational polytopes]\label{th:rational}
Let $(P_n)_{n\ge1}$ be a family of nonempty rational polytopes $P_n\subseteq\R^{d(n)}$ with $d(n)$ polynomially bounded, and suppose a polynomial $L$ is given such that every coordinate of every vertex of $P_n$ is a fraction whose numerator and denominator have at most $L(n)$ bits. Suppose that there is a deterministic algorithm that, given $n$ and $z\in\Z^{d(n)}$ in binary, returns the rational number $h_{P_n}(z)$ in time polynomial in $n$ and the encoding length of $z$. Then:
\begin{enumerate}
\item\label{it:rational-circuit} There are VEF circuits of polynomial size computing the support function $h_{P_n}$ on $\R^{d(n)}$. They have the form $c\mapsto h_{K_n}(\Phi_n(c))$, where $\Phi_n$ is a $\mpm$ circuit with several outputs and $K_n$ is the polytope of a single EF-support gate.
\item\label{it:rational-vef} There are polytopes $Q_n,R_n$ with $P_n+Q_n=R_n$, given by rational extended formulations of polynomial binary length. In particular $\vxc(P_n)$ is polynomially bounded.
\end{enumerate}
Both the circuits and the formulations can be constructed in time polynomial in $n$.
\end{theorem}

Every family as in Theorem~\ref{th:integral} satisfies the hypotheses of Theorem~\ref{th:rational}, because for an integral polytope the values $h_{P_n}(\pm e_i)$ bound the vertex coordinates. Thus the second statement also holds for integral families. For these, the bound on $\vxc(P_n)$ also follows from Theorem~\ref{th:integral} and the inequality
$\vxc(P)\le4\nnc(P)$ of Hertrich and Loho~\cite[Theorem~4.1]{HertrichLoho}.

Applying Theorem~\ref{th:integral} to the assignment and matching algorithms gives the following corollary. Barez~\cite{Barez} and Black et al.~\cite{BlackEtAlSuffice} obtain the same corollary in concurrent work discussed in Section~\ref{sec:related}.

\begin{corollary}[Assignment and matching]\label{cor:matching}
The tropical permanent of an $n\times n$ real matrix is computed by a $\mpm$ circuit of size polynomial in $n$. For every graph $G$, the support functions of the matching polytope and of the perfect matching polytope of $G$ are computed by $\mpm$ circuits of size polynomial in the number of vertices of $G$. Consequently these polytopes have polynomial neural network complexity and polynomial virtual extension complexity.
\end{corollary}

The perfect matching polytope of the complete graph $K_n$, for even $n$, thus has extension complexity $2^{\Omega(n)}$ and polynomial virtual extension complexity. More generally, Theorem~\ref{th:integral} gives polynomial-size networks for the support functions of integral polytopes whenever those functions can be evaluated in polynomial time on integer objectives.

For a $0/1$ polytope $P$, Rothvo{\ss}'s rounding theorem~\cite{RothvossBinary} implies that if $P$ has a small extended formulation, even one with arbitrary real coefficients, then there exists a small Boolean circuit that computes $h_P$ on integer objectives of bounded bit length. Applying our construction to this circuit gives a polynomial bound on the neural network complexity of $P$ in terms of its dimension and extension complexity. This answers a question of Hertrich and Loho~\cite{HertrichLoho} for $0/1$ polytopes.

\begin{corollary}[Small extensions give small circuits]\label{cor:xc}
For every nonempty $0/1$ polytope $P\subseteq\R^d$, the support function $h_P$ has a $\mpm$ circuit of size polynomial in $d$ and $\xc(P)$. In particular $\nnc(P)$ is bounded by a polynomial in $d$ and $\xc(P)$.
\end{corollary}

Corollary~\ref{cor:xc} is nonuniform. For each $P$ we prove that such a circuit exists, without giving an algorithm to construct it from a description of $P$.

Finally, the implications in Theorems~\ref{th:integral} and~\ref{th:rational} can be reversed. For rational families an efficient algorithm, VEF circuits and a virtual extended formulation are equivalent, and for integral families so are $\mpm$ circuits.

\begin{corollary}[Equivalence]\label{cor:equiv}
Let $(P_n)_{n\ge1}$ be a family of nonempty 
rational polytopes $P_n\subseteq\R^{d(n)}$ with $d(n)$ polynomially bounded, and suppose that a polynomial bound on the encoding length of the vertex coordinates is given, as in Theorem~\ref{th:rational}. Then the following are equivalent.
\begin{enumerate}
\item\label{it:eq-alg} There is an algorithm that, given $n$ and $z\in\Z^{d(n)}$ in binary, computes $h_{P_n}(z)$ in time polynomial in $n$ and the encoding length of $z$.
\item\label{it:eq-vefc} There are VEF circuits for $h_{P_n}$ that can be constructed in time polynomial in $n$.
\item\label{it:eq-vef} There are rational extended formulations of polytopes $Q_n,R_n$ with $P_n+Q_n=R_n$ that can be constructed in time polynomial in $n$.
\end{enumerate}
If the polytopes $P_n$ are integral, then no bound on the vertex coordinates has to be given, and the three statements are also equivalent to the following one.
\begin{enumerate}
\setcounter{enumi}{3}
\item\label{it:eq-mpm} There are $\mpm$ circuits for $h_{P_n}$ that can be constructed in time polynomial in $n$.
\end{enumerate}
\end{corollary}

\subsection{Scope of the hypotheses}

Our results give a polynomial bound on virtual extension complexity for rational polytopes with polynomially bounded vertex encodings over which one can optimize in polynomial time. Without a computational hypothesis, the bound can fail even for $0/1$ polytopes: almost all matroid base polytopes have exponential virtual extension complexity~\cite[Theorem~1.2]{BlackEtAl}. For these matroids, Theorem~\ref{th:bounded} therefore gives an exponential lower bound on the size of Boolean circuits that compute the maximum weight of a basis on integer objectives of polynomial bit length.

In Theorem~\ref{th:rational} we assume, in addition to a polynomial-time optimization algorithm, a polynomial bound on the encoding length of the vertex coordinates. To see why this bound is needed, let $P_m\subseteq\R^2$, for $m\ge2$, be the convex hull of the points $(t,t^2)$ with $t=0$ or $t=2^{-i}$ for $i=0,\ldots,2^{2^m}$. Every one of these points is a vertex. A short case analysis shows that an objective $w\in\Q^2$ can be optimized over $P_m$ in time polynomial in $m$ and the encoding length of $w$, because an objective that exposes a vertex with a long encoding must itself be long. On the other hand, a virtual extended formulation $P_m+Q=R$ needs at least $\log_2\lvert\operatorname{vert}(P_m)\rvert$ inequalities, since $R$ has at least as many vertices as $P_m$ and a system of $k$ inequalities defines a polyhedron with at most $2^k$ faces. Hence $\vxc(P_m)>2^m$.

In Theorem~\ref{th:rational} we bound the encoding length of each vertex coordinate separately. If all vertex coordinates of $P_n$ have a common denominator $\Lambda_n$ of polynomial bit length, then $\Lambda_n P_n$ is integral. In this case a polynomial-size $\mpm$ circuit followed by multiplication by $1/\Lambda_n$ suffices to compute $h_{P_n}$ (Remark~\ref{rem:common-denominators}). Under the hypotheses of Theorem~\ref{th:rational} alone, we do not know whether a polynomial-size circuit can dispense with the EF-support gate, even when multiplication by arbitrary real constants is allowed.

\subsection{Related work}\label{sec:related}

\paragraph{Concurrent work.} While we were preparing a human-readable version of this paper, Barez posted a preprint on Hexagon~\cite{Barez} obtaining a result similar to our theorem for integral polytopes. Both constructions turn a Boolean circuit for optimization on integer objectives into a polynomial-size circuit that computes the optimum value for every real objective. Barez starts from a circuit that returns a maximizing point, whereas our construction needs only the optimum value. Both results apply to the tropical permanent and to matching in general graphs.

Shortly afterwards, Black, Hertrich, Kober, Loho and Stargalla posted a preprint on Hexagon~\cite{BlackEtAlSuffice} that also obtains the integral case.
Their theorem applies more generally to positively homogeneous continuous piecewise linear functions whose linear pieces have integer coefficients of polynomial bit length. They show that efficient evaluation on integer inputs yields both a polynomial-size circuit on real inputs and a representation as the difference of the optima of two linear programs of polynomial encoding length. Neither preprint gives the corresponding two-LP result for rational polytopes under the hypothesis of Theorem~\ref{th:rational}, which bounds the encoding length of each vertex coordinate separately.

In the integral case, all three proofs use short integer directions to resolve successively finer comparisons between vertices. Barez obtains a maximizing point for a lexicographic objective built from these directions. Black et al.\ and the present paper use only optimum values. In each proof, these values determine how a maximizing vertex acts on a growing subspace of objectives. Black et al.\ recover this information by interpolation, and we recover it by taking the differences in Lemma~\ref{lem:read}. The proofs also differ in how they handle rounding. Both Barez and Black et al.\ run the entire computation with several rounding shifts and prove that a majority of the runs return the exact value. We use several shifted grids within each round and split the residual objective into shares whose contributions can be computed continuously. For rational polytopes, these contributions may involve multiplication by fractions, and our construction collects all such products into a single EF-support gate at the output.

\paragraph{Tropical circuits for combinatorial optimization.} Jerrum and Snir~\cite{JerrumSnir} and Jukna and Seiwert~\cite{JuknaSeiwert} proved exponential lower bounds for monotone arithmetic circuits computing the permanent and the spanning tree polynomial, respectively. Since these polynomials are homogeneous and multilinear, the bounds carry over to circuits with minimum and addition that compute the minimum weight of a perfect matching in $K_{n,n}$ and of a spanning tree in $K_n$~\cite[Theorem~3.6, Remark~3.17]{Jukna}. Jukna's question~\cite[Section~6.5, Problem~3]{Jukna} asks what happens for perfect matchings when subtraction is allowed. For minimum spanning tree the effect was already known: Hertrich and Sering~\cite[Theorem~1]{HertrichSering} gave an explicit ReLU network of size $O(n^3)$ that computes the minimum spanning tree value for arbitrary real edge weights.

\paragraph{ReLU networks.} 
Every continuous piecewise linear function on $\R^d$ is computed exactly by a ReLU network with $\lceil\log_2(d+1)\rceil$ hidden layers~\cite[Theorem~2.1]{AroraEtAl}, but in general with no polynomial bound on its size; lower bounds on the depth are studied by Hertrich et al.~\cite{HertrichEtAlDepth}. Zhang, Naitzat and Lim~\cite{ZhangNaitzatLim} observed that a ReLU network with integer weights computes a difference of two tropical polynomials, that is, of two convex piecewise linear functions. For a support function this is the form $h_P=h_R-h_Q$ of a virtual extended formulation. Polynomial-size ReLU networks that compute an optimum value exactly for all real inputs were known for minimum spanning trees and for maximum flows~\cite{HertrichSering}. Since $\mpm$ circuits and ReLU networks with weights in $\{-1,0,1\}$ simulate each other with polynomial overhead (compare~\cite{HertrichSering,HertrichStargalla}), Theorem~\ref{th:integral} gives such networks for every family of integral polytopes over which one can optimize in polynomial time.

\paragraph{Linear programs for problems in $\mathsf P$.} In an acyclic directed graph, the convex hull of the incidence vectors of $s$--$t$ paths is exactly the polytope of nonnegative unit $s$--$t$ flows, by the flow decomposition theorem
(e.g.,~\cite[Theorem~3.5]{AhujaMagnantiOrlin}). Thus, when a dynamic program represents feasible solutions as paths in such a graph, the flow variables give an extended formulation for the convex hull of the solutions, provided the solution vector is a linear function of the path incidence vector. Martin, Rardin and Campbell~\cite{MartinRardinCampbell} generalize this construction to a class of dynamic programs in which a solution to one subproblem can be assembled from solutions to several smaller ones.

Linear programming is $\mathsf P$-complete: it is log-space hard for $\mathsf P$~\cite{DobkinLiptonReiss} and solvable in polynomial time~\cite{Khachiyan}. So every problem in $\mathsf P$ reduces to a single linear program, but this program is computed from the instance and differs from one instance to the next.

Avis and Tiwary~\cite{AvisTiwary} introduced $\mathcal H$-free extension complexity, where a separation oracle handles a specified family $\mathcal H$ of valid inequalities. These inequalities are omitted when measuring the size of the formulation. For the matching polytope, one can take $\mathcal H$ to be the family of odd-set inequalities. Avis, Bremner, Tiwary and Watanabe~\cite{AvisEtAl} compile polynomial-time algorithms into linear programs of polynomial size. 
Their \emph{weak extended formulations} decide a problem by optimizing an objective that encodes the input. The constraints of such a formulation are fixed for all inputs of a given size, but the formulation need not project onto the polytope of the problem, and the linear program has to give the right answer only for the objectives that encode inputs. For weighted matching they use a sequence of linear programs, whose number is logarithmic in the weight of the optimum, and ask whether one suffices. %

Rothvo{\ss}~\cite{RothvossBinary} showed that an extended formulation of a $0/1$ polytope can be rounded to one of polynomial encoding length that approximates the polytope arbitrarily well, and deduced that problems with compact formulations have polynomial-size Boolean circuits. Corollary~\ref{cor:xc} combines his rounding theorem with Theorem~\ref{th:bounded}.

Hrube\v{s} and Yehudayoff~\cite{HrubesYehudayoff} studied an algebraic counterpart of the identity $P+Q=R$. They observed that if a monotone arithmetic circuit of size $s$ computes a nonzero polynomial $f$ using division, then $fh=g$ for two polynomials $g,h$ with division-free monotone circuits of size $O(s)$. Taking Newton polytopes gives $\operatorname{Newt}(f)+\operatorname{Newt}(h)=\operatorname{Newt}(g)$.

\subsection{Organization}

In Section~\ref{sec:prelims} we collect the notation and facts we need about polytopes, circuits and lattices, and in Section~\ref{sec:outline} we outline the proof. In Sections~\ref{sec:models} and~\ref{sec:directions} we develop the tools for the construction. In Section~\ref{sec:construction} we give the construction for a single polytope and prove Theorem~\ref{th:bounded}, from which the main theorems follow. In Section~\ref{sec:vef} we convert VEF circuits into virtual extended formulations. We derive consequences of the main theorems in Section~\ref{sec:consequences} and pose open problems in Section~\ref{sec:open}.

\section{Preliminaries and proof outline}\label{sec:prelims}

\subsection{Notation}\label{sec:notation}

Throughout, $\pos x=\max\{0,x\}$, and $e_i$ is the $i$-th unit vector. For a vector, $\norm\cdot$ is the infinity norm, $\lVert\cdot\rVert_1$ the $\ell_1$-norm and $\lVert\cdot\rVert_2$ the Euclidean norm. For a matrix $A=(a_{ij})$, $\norm A=\max_i\sum_j\lvert a_{ij}\rvert$ is the induced norm, so that $\norm{Ax}\le\norm A\,\norm x$ for every vector $x$. 
For a matrix $A$ and a set $S$ of vectors, we write $AS=\{Ax:x\in S\}$ for the image of $S$ under $A$.
We write $\dist(x,S)$ for the distance from a real number $x$ to a set $S$ of real numbers, and $\dist_\infty(x,S)$ for the distance from a vector $x$ to a set $S$ of vectors in the infinity norm.

A linear subspace of $\R^d$ is \emph{rational} if it is spanned by rational vectors, or equivalently by integer vectors. The \emph{encoding length}, or binary length, of an integer is the number of bits of its binary representation, including a sign bit. That of a rational number is the sum of the encoding lengths of its numerator and denominator, when it is written in lowest terms with a positive denominator; and that of a vector, a matrix or a linear system is the sum over its entries.

\subsection{Polytopes and support functions}\label{sec:polytopes}

We recall some standard definitions and properties of polytopes and their support functions (see, e.g.,~\cite[Section~1.7]{Schneider}).
Let $P\subseteq\R^d$ be a nonempty polytope. The \emph{support function} of $P$ is
$h_P(c)=\max\{c^\T x:x\in P\}$ for $c\in\R^d$. The support function $h_P$ is convex, piecewise linear,
positively homogeneous and continuous.
The maximum is attained at a vertex of $P$. A vertex at which it is attained is said to \emph{maximize} $c$ over $P$ and is called a \emph{maximizer} of $c$. For nonempty polytopes $P$ and $Q$, with their Minkowski sum $P+Q$ and their
Cartesian product $P\times Q$, we have
\[
   h_{P+Q}=h_P+h_Q,\qquad h_{P\times Q}(u,v)=h_P(u)+h_Q(v).
\]

A \emph{rational extended formulation} of a polytope $K\subseteq\R^k$ consists of a rational system $Fy\le f$, $Gy=g$ whose solution set is nonempty and bounded, and a rational affine map $\pi$ that maps this solution set onto $K$. Its binary length is the encoding length of $F,f,G,g$ and $\pi$. Then $h_K(u)=\max\{u^\T\pi(y):\ Fy\le f,\ Gy=g\}$ is the 
optimum value of a linear program.

\subsection{Circuit models}\label{sec:circuits}

A \emph{$\mpm$ circuit} (see~\cite[Section~6.1]{Jukna} and~\cite{HertrichStargalla}) is a directed acyclic graph with $d$ \emph{input nodes}
$x_1,\dots,x_d$, which have no incoming edges, and one or more designated
\emph{output nodes}. Every other node $v$ is a \emph{gate}; it has an ordered pair
of children, not necessarily distinct, from which edges lead to $v$, and it computes
$\max\{x,y\}$, $x+y$ or $x-y$ from the values $x,y$ of its children. On an input
$c\in\R^d$, the value of $x_i$ is $c_i$, and the circuit computes the values of its
output nodes. Its \emph{size} is the number of gates.
The nodes are also called \emph{wires}, and a wire is identified with the value it carries. There are no constants, but $x-x$ provides a zero wire. We freely use
\[
   \min\{x,y\}=x+y-\max\{x,y\},\qquad \pos x=\max\{0,x\},
\]
and multiplication by a fixed integer $k$, which costs $O(\log(\lvert k\rvert+2))$ gates by repeated doubling.

An \emph{EF-support gate} carries a rational extended formulation of a polytope $K\subseteq\R^k$ and outputs $h_K(u)$ on its $k$ input wires $u$; its \emph{size} is the binary length of this formulation. A \emph{VEF circuit} has the gates of a $\mpm$ circuit and EF-support gates. Its \emph{size} is the 
number of its maximum, addition and subtraction gates plus the sizes of its EF-support gates. Every gate in either model computes a continuous positively homogeneous function of its inputs, and hence so does every wire. 

EF-support gates alone can express all the other gates: $\max\{x,y\}$, $x+y$ and $x-y$ are $h_K(x,y)$ for $K=\conv\{e_1,e_2\}$, $\{(1,1)\}$ and $\{(1,-1)\}$, and multiplication by a fixed rational $r$ is $h_K$ for the
trivial polytope $K=\{r\}\subseteq\R$. The circuits we construct, however, are $\mpm$ circuits followed by a single EF-support gate at the output (Theorems~\ref{th:rational} and~\ref{th:bounded}).

A \emph{Boolean circuit}~\cite[Chapter~6]{AroraBarak09} is a directed acyclic graph with $n$ \emph{input nodes}
$x_1,\dots,x_n$, which have no incoming edges, and one or more designated
\emph{output nodes}. Every other node is a \emph{gate}: an AND or OR gate with two
children, a NOT gate with one child, or one of the constants $0$ and $1$ with none.
On an input $\chi\in\{0,1\}^n$, the value of $x_i$ is $\chi_i$, every gate computes
its Boolean function of the values of its children, and the circuit outputs the
values of its output nodes. Its \emph{size} is the number of gates.
An algorithm that runs in polynomial time can be simulated, on inputs of a fixed
length $n$, by a Boolean circuit of size polynomial in $n$, which can be constructed
in time polynomial in $n$.

\subsection{Lattices and integer linear algebra}\label{sec:lattices}

We use a few standard facts; see Schrijver~\cite{Schrijver} for proofs. A \emph{lattice} is a set $W\Z^k=\{W\lambda:\lambda\in\Z^k\}$, where $W\in\R^{n\times k}$ has linearly independent columns $w_1,\dots,w_k$. These columns form a \emph{basis} of the lattice, $W$ is a \emph{basis matrix}, and $k$ is the \emph{rank}. For a rational linear subspace $V\subseteq\R^d$, the set $V\cap\Z^d$ is a lattice of rank $\dim V$.

\emph{Normal forms.} Every integer matrix $A$ of rank $r$ has a \emph{Smith normal form}: there are unimodular matrices $S,S'$ such that the only nonzero entries of $SAS'$ are the first $r$ diagonal entries $s_1,\dots,s_r$, which are positive integers such that each of them divides the next.
Every lattice $\mathcal L\subseteq\Z^d$ has a canonical basis matrix, its \emph{Hermite normal form}, which depends only on $\mathcal L$ and can be computed in polynomial time from any basis matrix of $\mathcal L$. The Smith normal form, together with $S$ and $S'$, can also be computed in polynomial time~\cite{KannanBachem}.

\subsection{Outline of the proof of the main theorems}\label{sec:outline}
Let $P\subseteq\R^d$ be a nonempty rational polytope. 
Fix an objective $c\in\R^d$ and a vertex $p$ of $P$ that maximizes $c$, so that $h_P(c)=p^\T c$.
The construction never determines $p$. Instead it maintains a subspace $U$ on which
the linear function $x\mapsto p^\T x$ can be evaluated exactly, and it extends $U$
until $U$ contains $c$.

\emph{The idea.} Call an integer vector $a$ compatible with $c$ (Definition~\ref{def:compatible}) if for all vertices $u,u'$ of $P$, $a^\T u>a^\T u'$ implies $c^\T u>c^\T u'$. Every maximizer of $c$ then also maximizes $a$. We will see in Section~\ref{sec:reading} that if $U$ is spanned by
vectors compatible with $c$, then $p^\T x$ can be computed for every $x\in U$ from $d+1$ values of $h_P$ at integer points, and such values are what the given optimization algorithm provides. The construction runs in rounds. It keeps a vector $w\in U$ together with $p^\T w$. In each round it adds to $w$ a projection of the remainder $c-w$ onto $U$, given by an integer matrix (Section~\ref{sec:integer-projections}). This step is exact, because the real vector $c-w$ is only multiplied by integers. The round also adds a new compatible vector, computed from a coarse approximation of $c-w$ (Section~\ref{sec:finding}); so $\dim U$ increases at least in every second round. After $2d+2$ rounds, $w=c$ and $p^\T w=h_P(c)$.

Rounding $c$ itself would not work: under a rounded vector, two vertices whose values under $c$ differ only slightly can appear in the reverse order, and since $c$ is an arbitrary real vector, no fixed precision excludes this. 
Under a compatible vector the order is never reversed; it can only happen that $a^\T u=a^\T u'$ although $c^\T u\ne c^\T u'$, and such pairs are separated by the vectors added in later rounds.

\emph{Carrying this out in a circuit.} 
A $\mpm$ circuit has no constants, cannot multiply two wires, computes a continuous function of $c$, and
cannot divide. Each of these restrictions is overcome by a tool of Section~\ref{sec:models}.
\begin{itemize}
\item \emph{No constants, no multiplication.} Integers are carried as bits multiplied by a real number, their scale. Boolean algorithms run on such bits, and a real number can be multiplied by an integer carried in this way (Section~\ref{sec:scaled});
\item \emph{Continuity.} A circuit cannot turn a real vector into an integer one directly, because the result would jump as the input varies. Instead, the integer vector is produced at a scale that shrinks to zero wherever it would jump, which keeps every wire continuous (Section~\ref{sec:rounding}).
\item \emph{No division.} For non-integral $P$, the values $p^\T x$ are fractions whose denominators depend on $c$; dividing by such a denominator is the one place where an EF-support gate is needed (Section~\ref{sec:division}).
\end{itemize}

In Section~\ref{sec:construction} we build the circuit from these tools. The vectors found in different rounds come at different scales, and the circuit must switch continuously between using a vector and not using it, while $\dim U$ still increases often enough. We therefore first describe a round with exact arithmetic and isolate the properties on which correctness rests, and then build a circuit whose rounds have the same properties.

\section{Real-valued circuits that compute with bits}\label{sec:models}

In this section and the next, we establish technical results needed later.

\subsection{Binary integers encoded at a scale}\label{sec:scaled}

Observe that a Boolean circuit can be turned into a $\mpm$ one (cf.~\cite[Section~1.2]{HertrichSering}). First, add a gate $g$ computing the maximum over all inputs.
Now replace every AND gate by a $\min$, OR by a $\max$, and NOT by $x \mapsto g - x$.
On binary inputs, the Boolean and the $\mpm$ circuit give the same output with one exception: if all input bits are $0$, the $\mpm$ circuit
outputs only zeros. This is unavoidable since a $\mpm$ circuit without constants computes positively homogeneous functions.

Rather than binary inputs, our circuit receives $d$ real numbers, namely $c \in \R^d$, and all binary values we work with need to
be represented ``at a scale''.

\begin{definition}[Scaled bits]
    Let $g\geq 0$ be the value of a wire. A bit $\chi \in \{0,1\}$ is \emph{encoded at scale} $g$ by a wire of value $g\chi$.
    An integer is encoded at scale $g$ if its sign bit and a fixed number of bits representing its absolute value are encoded at scale $g$.
    Vectors, matrices and fractions (as numerator and positive denominator) are encoded entry by entry.
\end{definition}
For example, when the bit vector $(1,0,1,0)^\T$ is encoded at scale $g$, the vector of wire values is $(g,0,g,0)^\T$.

\begin{lemma}\label{lem:held}
The following operations are performed by $\mpm$ circuits.
\begin{enumerate}
\item\label{it:held-boolean} \emph{Boolean computation.} If a Boolean circuit with $m$ gates computes $\Gamma$ and the bits of $x$ are encoded at scale $g$, then the bits of $\Gamma(x)$ are obtained at scale $g$ with $O(m)$ gates.
\item\label{it:held-scale} \emph{Change of scale.} If $\chi$ is encoded at scale $g$ by the wire $B$ and $0\le g'\le g$, then $\min\{B,g'\}$ encodes $\chi$ at scale $g'$. For a positive integer $k$, the wire $kB$ encodes $\chi$ at scale $kg$.
\item\label{it:held-merge} \emph{Merging $n$ representations.} If wires $B_1,\dots,B_n$ encode the same bit at scales $g_1,\dots,g_n$, then $\max_jB_j$ encodes it at scale $\max_jg_j$, and $\sum_jB_j$ encodes it at scale $\sum_jg_j$.
\item\label{it:held-mult} \emph{Multiplication.} If $m$ wires encode an integer $a$ at scale $g$ and $t$ is a real wire with $\lvert t\rvert\le g$, then the real value $a\cdot t$ is computed with $O(m)$ gates.
In particular, $a \cdot g$ can be computed from integer $a$ encoded at scale $g$.
\end{enumerate}
\end{lemma}

\begin{proof}
For the first statement, translate the gates as at the beginning of this subsection, but with the scale wire $g$ in place of the maximum over the inputs: NOT becomes $x\mapsto g-x$, and the constants $1$ and $0$ become $g$ and $g-g$. This is correct even when all input bits are zero.

The second and third statements are immediate.

For the fourth statement, we first show how to multiply a single bit $\chi$ by $t$. Let $B$ be the wire encoding $\chi$ at scale $g$, and define
\begin{equation}\label{eq:sel}
   \sel(B,t)=\min\{B,\pos t\}-\min\{B,\pos{-t}\}.
\end{equation}
Since $\lvert t\rvert\le g$, this gives $0$ when $\chi=0$ and $t$ when $\chi=1$. Thus $\sel(B,t)=\chi t$.

Let $\chi_k$ be the $k$-th bit of $|a|$ and let $\varsigma$ be the sign bit.
For each $k$, a Boolean computation forms the two bits $\chi_k\wedge\neg\varsigma$ and $\chi_k\wedge\varsigma$, encoded by wires $B_k^+$ and $B_k^-$, respectively.
Since $|t| \leq g$, the select operation~\eqref{eq:sel} gives
\[
    a\cdot t = \sum_{k=0}^{m-2} 2^k \bigl(\sel(B_k^+,t) - \sel(B_k^-,t)\bigr).
\]
    The sum goes to $m-2$ because one of the $m$ wires encodes the sign bit. We evaluate it by Horner's method: starting from $y_{m-1}=0$, let
\[
    y_k=y_{k+1}+y_{k+1}+\sel(B_k^+,t)-\sel(B_k^-,t)\qquad(k=m-2,\dots,0),
\]
so that $y_0=a\cdot t$. Each step uses $O(1)$ $\mpm$ gates, so $O(m)$ are needed in total.
\end{proof}

\subsection{Scaled integers from real numbers}\label{sec:rounding}

Given $u\in\R^d$, a scale $g>0$ and a fixed integer $M\ge1$, we would like to compute the integer vector $\lfloor Mu/g\rfloor$, rounded down in every coordinate, and encode it at scale $g$. In other words, we want to know which cell of the grid $\frac gM\Z^d$ contains $u$. This cannot be done exactly because $\lfloor Mu/g\rfloor$ does not depend continuously on $u$, while every wire of a circuit does.

The following example in one dimension shows what can be done instead. For this example we allow constants. In the proof we use multiples of $g$ instead.
Let $y \in [0, K+1)$ for some integer $K\ge0$.
The $k$-th bit $\chi_k$ of the binary representation of $\lfloor y\rfloor \in [0, K]$ is $1$ exactly if
\[
y \in \bigcup_{i\geq 0} \left[(2i+1)2^k, (2i+2)2^k\right).
\]
The continuous function
\[
Z_k = \pos{\dist(y-2^{k-1}, 2^{k+1}\Z)-2^{k-1}}
\]
is zero if $\chi_k=0$, and at least $\dist(y, \Z)$ if $\chi_k=1$, because the ends of the intervals above are integers. Thus $\min\{\dist(y, \Z), Z_k\}$ encodes $\chi_k$ at the common scale $\dist(y, \Z)$. So the bits themselves can be computed continuously. What fails is the scale $\dist(y,\Z)$, the distance from $y$ to the grid $\Z$. It drops to zero exactly at the grid points, where $\lfloor y\rfloor$ is discontinuous.

To multiply an encoded integer by any real number of absolute value at most $g$ using Lemma~\ref{lem:held}(\ref{it:held-mult}), we need an encoding at scale at least $g$. With a single grid the scale drops to zero at grid points, so we use several shifted grids to ensure that at least one gives an encoding at scale $g$. Shifting a grid by $j/(d+1)$ of its period along the diagonal, for $j=0,\dots,d$, so that every point is far from the cell boundaries of at least one of the shifted grids, is a known technique in computational geometry. Bern~\cite{Bern} introduced shifted quadtrees, and Chan~\cite[Lemma~3.3]{Chan} showed that these $d+1$ shifts suffice; for an exposition see the book of Har-Peled~\cite{HarPeled}. The reason is that each of the $d$ coordinates of a point is close to a cell boundary of at most one of the shifted grids. After rescaling, a shifted grid that keeps all coordinates far from its boundaries gives bits encoded at the full scale $g$. Fearnley, Goldberg, Hollender and Savani~\cite[Section~5.1]{FearnleyEtAl} also use nearby grid points to handle failures of bit extraction in a continuous piecewise linear circuit. In Lemma~\ref{lem:grids} we construct a polynomial-size circuit that uses these shifted grids to produce scaled integer approximations in any dimension.

\begin{lemma}\label{lem:grids}
Let $\Lambda\ge1$ be a power of two and $N\ge1$ an integer. There is a $\mpm$ circuit of size polynomial in $d$, $\log\Lambda$ and $\log(N+1)$ with the following property. On input $u\in\R^d$ and $g\ge0$ with $\norm u\le\Lambda g$ it produces for each $j=0,\ldots,d$ a scale $g_j \in [0,g]$, and an integer vector $a^{(j)}\in\Z^d$ encoded at scale $g_j$, such that
\begin{enumerate}
\item $g_j=g$ for at least one $j$, and
\item For each $j$ with $g_j>0$, we have $\displaystyle\Bigl\lVert\frac{a^{(j)}}{(d+1)N}-\frac ug\Bigr\rVert_\infty\le\frac2N$.
\end{enumerate}
The entries of $a^{(j)}$ have absolute value at most $(d+1)N(\Lambda+2)$.
\end{lemma}

\begin{proof}
Let $\tau$ and $x$ be wires such that $\tau\geq 0$ and $0 \leq x \leq 2^h\tau$ for a fixed integer $h\geq 0$.
We can compute the distance $\dist(x, \tau\Z)$: for $k = h, h-1, \ldots, 0$ replace $x$ by $\min\{x, 2^k\tau - x\}$.
Each step folds the interval $[0,2^k\tau]$ onto its left half. The reflection $x\mapsto 2^k\tau-x$ maps the lattice $\tau\Z$ onto itself, so the fold preserves the distance to $\tau\Z$.
After the last fold the value lies in $[0,\tau/2]$, where $0$ is a nearest lattice point. The final value therefore equals the distance of the original $x$ to $\tau\Z$. This requires $O(h)$ gates. This repeated folding is the standard construction of a triangle wave (also called a sawtooth function) by a ReLU network; see~\cite[Section~3.3]{Telgarsky} and~\cite[proof of Proposition~2]{Yarotsky}. Here the period is given by the wire $\tau$ instead of a constant.

We now give the construction. Put $\tau = 2(d+1)\Lambda g$; for $j=0,\ldots,d$ and $i=1,\dots,d$ let
\begin{align*}
   X_{ji} &= (d+1)\Lambda N(u_i+\Lambda g)+2j\Lambda g, \\
   g_j    &= \min\bigl\{g,\;2\min_{1\le i\le d}\dist(X_{ji},\tau\Z)\bigr\}.
\end{align*}
Assume $g>0$; otherwise all wires are zero. Then $X_{ji}/\tau=\tfrac N2(u_i/g+\Lambda)+j/(d+1)$ lies in $[0,N\Lambda+1]$, so the distances are computed as above with $h=O(\log(N\Lambda+2))$. For fixed $i$ the $d+1$ numbers $X_{0i},\dots,X_{di}$ are equally spaced modulo $\tau$ with gaps $2\Lambda g\ge2g$, so at most one of them has distance less than $g/2$ from $\tau\Z$. There are $d$ coordinates and $d+1$ shifts, so for some $j$ all the distances are at least $g/2$, and then $g_j=g$.

Let $Q_{ji}=\lfloor X_{ji}/\tau\rfloor$. This integer is not computed as a real number, but its bits are obtained at scale $g_j$ as in the example before the lemma, with the lattice $\tau\Z$ in place of $\Z$. Bit $k$ of $Q_{ji}$ is one exactly when $X_{ji}$ lies in the second half of a period of length $2L$, where $L=2^k\tau$. The quantity
\[
   Z=\pos{\dist(X_{ji}-L/2,\,2L\Z)-L/2}
\]
is zero on the first halves, and on the second halves it is at least $\dist(X_{ji},\tau\Z)\ge g_j/2$, because their ends lie in $\tau\Z$. Hence $\min\{g_j,2Z\}$ encodes bit $k$ of $Q_{ji}$ at scale $g_j$. The distance is computed by the folding procedure after adding $2L$ to make the argument nonnegative.

Finally a Boolean computation at scale $g_j$ gives the integers
\[
   a^{(j)}_i=2(d+1)Q_{ji}-(d+1)N\Lambda-2j
\]
including the sign bit.
From $Q_{ji}\le X_{ji}/\tau<Q_{ji}+1$ we get $0\le u_i/g-a^{(j)}_i/((d+1)N)<2/N$, which also implies the bound on the entries.
\end{proof}

Note that the denominator $(d+1)N$ of the approximation does not depend on $\Lambda$. We use this fact in Lemma~\ref{lem:shares}(\ref{it:shares-size}) to bound the bit length after one round, and in Section~\ref{sec:size} we use that bound over all rounds.

\subsection{Dividing by a value encoded in bits}\label{sec:division}

By Lemma~\ref{lem:held}(\ref{it:held-mult}), if an integer $a$ is encoded at scale $g$ and $\lvert t\rvert\le g$, the circuit can compute $a\cdot t$. If a positive integer $k$ is also encoded at scale $g$, we show in the next lemma how to compute $(a/k)\cdot t$ using one EF-support gate. We use this for rational polytopes whose vertex coordinates have denominators of polynomial bit length, even though a common denominator for all vertices may require more than polynomially many bits.

\begin{lemma}[Rational multiplication]\label{lem:rational-readout}
Let $t$ be a real wire, and let integers $a$ and $k\ge1$ be encoded at a scale $g\ge\lvert t\rvert$. Then $(a/k)\cdot t$ is computed by a $\mpm$ circuit followed by a single EF-support gate, whose polytope depends only on an upper bound on $k$.

More precisely, let $m,\ell\ge1$ be integers. There are a polytope $K_\ell\subseteq\R^{\ell+1}$ with a rational extended formulation of binary length polynomial in $\ell$, and a $\mpm$ circuit $\Psi$ of size polynomial in $m+\ell$, such that the following holds. If $\lvert t\rvert\le g$, $m$ wires encode $a$ at scale $g$, and $1\le k\le2^\ell$ is encoded at scale $g$, then
\[
    h_{K_\ell}\bigl(\Psi(g,t,a,k)\bigr)=\frac{at}{k}.
\]
\end{lemma}

\begin{proof}
The idea is to use a polytope whose vertices have the numbers $1/j$, for all possible denominators $j$, as a coordinate, and to let $\Psi$ produce an objective that is maximized at the vertex belonging to the given $k$. For $j=1,\dots,2^\ell$ let $b^{(j)}\in\{0,1\}^\ell$ be the binary representation of $j-1$, so that $j=1+\sum_{i<\ell}2^ib^{(j)}_i$. Let
\[
 K_\ell=\Bigl\{(z,x)\in\R\times\R^\ell:\ 0\le x_i\le z\ (0\le i<\ell),\quad
                 z+\sum_{i<\ell}2^ix_i=1\Bigr\}.
\]
If $z=0$, then $x=0$, which violates the equation; so $z>0$ on $K_\ell$, and $K_\ell$ is bounded because $0\le x_i\le z\le1$. At a vertex, $\ell+1$ linearly independent constraints are active. The equation is one of them, and for each $i$ at most one of $x_i\ge0$ and $x_i\le z$ is active because $z>0$. Hence every $x_i$ equals $0$ or $z$ at a vertex, and the equation then determines $z$. So the vertices of $K_\ell$ are the points
\[
   \frac1j\bigl(1,b^{(j)}\bigr),\qquad j=1,\dots,2^\ell .
\]

The circuit $\Psi$ first computes $u=at$ by Lemma~\ref{lem:held}(\ref{it:held-mult}). Since $\lvert a\rvert<2^{m-1}$, we have $\lvert u\rvert\le G$ for $G=2^{m-1}g$. A Boolean computation gives the bits $b^{(k)}_i$ of $k-1$ at scale $g$, and multiplying these wires by $2^{m-1}$ gives the wires $Gb^{(k)}_i$. With $N=2^\ell$, the output of $\Psi$ is the objective with coefficient
\[
   u-(N+1)\sum_{i<\ell}Gb^{(k)}_i\quad\text{for }z,
   \qquad
   (N+1)\bigl(2Gb^{(k)}_i-G\bigr)\quad\text{for }x_i .
\]
For bits $r,s\in\{0,1\}$ we have $r+s-2rs=\lvert r-s\rvert$. Hence the value of the objective at the vertex belonging to $j$ is
\[
   \frac{u-(N+1)G\cdot\bigl\lvert\{i:b^{(k)}_i\ne b^{(j)}_i\}\bigr\rvert}{j}.
\]
For $j=k$ this is $u/k\ge-G$. For any other $j$ the bits differ in at least one place, so the value is at most $(G-(N+1)G)/j=-NG/j\le-G$, because $j\le N$. The maximum over $K_\ell$ is therefore $u/k=at/k$.
\end{proof}

\begin{remark}\label{rem:product}
Several applications of Lemma~\ref{lem:rational-readout} whose results are only added can share one EF-support gate, because
\[
   h_{K_\ell\times\dots\times K_\ell}(u_1,\dots,u_n)=h_{K_\ell}(u_1)+\dots+h_{K_\ell}(u_n).
\]
A formulation of the product is obtained by taking $n$ copies of the formulation of $K_\ell$, each with its own variables.
\end{remark}

\section{Compatible vectors}\label{sec:directions}

In this section $P\subseteq\R^d$ is a nonempty polytope, and $L,\Delta\ge1$ are integers such that every vertex $u$ of $P$ satisfies $\norm u\le2^L$ and $D_uu\in\Z^d$ for some integer $1\le D_u\le\Delta$. The polytope is integral exactly when one can take $\Delta=1$. We put
\[
    \cD=\{D_uD_{u'}(u-u'):\ u,u'\text{ vertices of }P\}.
\]
The elements of $\cD$ are integer vectors. Since $\norm{u-u'}\le2^{L+1}$ and $D_u,D_{u'}\le\Delta$, their infinity norm is at most
\[
   H=2^{L+1}\Delta^2.
\]
For any two vertices $u$ and $u'$, the difference $x^\T u-x^\T u'$ has the same sign as $x^\T v$, where $v=D_uD_{u'}(u-u')$. The circuit uses the bound $H$ without listing the elements of $\cD$.

\begin{definition}\label{def:compatible}
Let $\cT\subseteq\R^d$ and $q\in\R^d$. A vector $a$ is \emph{compatible with $q$ on $\cT$} if
\[
   \sgn(v^\T a)\in\{0,\sgn(v^\T q)\}\qquad\text{for every }v\in\cT .
\]
\end{definition}

To see what this means, take $\cT=\cD$. For vertices $u,u'$ of $P$ and $v=D_uD_{u'}(u-u')$, we can tell whether $q^\T u$ is larger than, equal to, or smaller than $q^\T u'$ from the sign of $v^\T q$.
So $a$ is compatible with $q$ on $\cD$ exactly if for all vertices $u,u'$ of $P$
\[
   q^\T u>q^\T u'\ \Rightarrow\ a^\T u\ge a^\T u'
   \qquad\text{and}\qquad
   q^\T u=q^\T u'\ \Rightarrow\ a^\T u=a^\T u'.
\]
In particular, a vertex that maximizes $q$ also maximizes $a$. The conditions are preserved under sums and positive multiples, so the vectors compatible with $q$ on $\cT$ form a convex cone.

For the rest of this section we fix an objective $c\in\R^d$ and a vertex $p$ of $P$ that maximizes $c^\T x$. We write ``compatible with $c$'' for ``compatible with $c$ on $\cD$.''

\begin{lemma}\label{lem:compatible}
Let $a$ be compatible with $c$.
Then every vertex of $P$ that maximizes $c$ also maximizes $a$, so $h_P(a)=p^\T a$. If $p'$ is another vertex that maximizes $c$, then $p'^\T a=p^\T a$.
\end{lemma}

\begin{proof}
For a vertex $u$, the vector $v=D_pD_u(p-u)$ lies in $\cD$ and $v^\T c\ge0$, hence $v^\T a\ge0$. If $u$ also maximizes $c$, then $v^\T c=0$ and hence $v^\T a=0$.
\end{proof}

\subsection{Integer projections}\label{sec:integer-projections}

In Section~\ref{sec:construction} we use a projection to decompose a vector into a part in a given rational subspace and a remainder. We choose a projection matrix with integer entries so that the circuit can compute the matrix--vector product using Lemma~\ref{lem:held}(\ref{it:held-mult}), provided the entries are encoded at a scale at least as large as the infinity norm of the vector. In the next lemma we show how to compute such a matrix in polynomial time from any list of rational vectors spanning the subspace.

\begin{lemma}\label{lem:integer-projection}
For every rational subspace $V\subseteq\R^d$ there is an integer matrix $J_V$ with
$J_V\R^d=V$ and $J_Vx=x$ for every $x\in V$.
The matrix can be computed in polynomial time
from any rational spanning list of $V$, and the result does not depend on the choice
of the list.
If $V$ is spanned by integer vectors with entries of at most $\ell$ bits, the entries of $J_V$ have bit length polynomial in $d$ and $\ell$.
\end{lemma}

\begin{proof}
For $V=0$ take the zero matrix. Otherwise clear denominators in the spanning list to obtain an integer matrix $A$ of rank $r$ whose columns span $V$. If $SAS'$ is a Smith normal form of $A$ with unimodular $S,S'$, the first $r$ columns of $S^{-1}$ form a basis of the lattice $V\cap\Z^d$. Bring this basis into Hermite normal form and call the result $B_V$; it is determined by the lattice, hence by $V$.

The lattice $V\cap\Z^d$ is saturated: if $kz\in V$ for $z\in\Z^d$ and a nonzero integer $k$, then $z\in V$. Hence the Smith normal form of $B_V$ is $\binom{I_r}{0}$. A fixed deterministic procedure gives unimodular matrices $E,F$ with $EB_VF=\binom{I_r}{0}$. Then $L_V=F\,(I_r\ \,0)\,E$ is an integer matrix with $L_VB_V=I_r$, and $J_V=B_VL_V$ is as required. Smith and Hermite normal forms and their multipliers can be computed with polynomial bit complexity~\cite{KannanBachem}. For the last statement, apply the computation to a linearly independent sublist of the given short spanning list; it leads to the same matrix $B_V$ and therefore to the same $J_V$.
\end{proof}
\subsection{Reading the maximizer on a subspace}\label{sec:reading}

Let $V$ be spanned by integer vectors compatible with $c$. By Lemma~\ref{lem:compatible}, all maximizers of $c$ have the same product with every vector of $V$. We now show how to obtain these products from a few values of $h_P$.

\begin{definition}\label{def:represents}
Let $V$ be spanned by integer vectors compatible with $c$. A vector $y\in V\cap\Z^d$ \emph{represents $c$ on $V$} if
\[
   \sgn(v^\T y)=\sgn(v^\T c)\qquad\text{for every }v\in\cD\setminus V^\perp .
\]
\end{definition}

Equivalently, in terms of the vertices of $P$: $y$ represents $c$ on $V$ if for all vertices $u,u'$ of $P$ with $x^\T u\ne x^\T u'$ for some $x\in V$, we have $y^\T u>y^\T u'$ exactly when $c^\T u>c^\T u'$.

\begin{lemma}\label{lem:represents}
Let $V$ be spanned by a list of integer vectors compatible with $c$. Then
\begin{enumerate}
\item\label{it:rep-nonzero} $v^\T c\ne0$ for every $v\in\cD\setminus V^\perp$;
\item\label{it:rep-sum} the sum $y$ of the vectors of the list represents $c$ on $V$.
\end{enumerate}
\end{lemma}

\begin{proof}
If $v\in\cD$ and $v^\T c=0$, then $v^\T a=0$ for every vector $a$ compatible with $c$ by the definition of compatibility, and hence $v\in V^\perp$. This proves the first statement. In terms of vertices: if $u,u'$ are vertices of $P$ with $x^\T u\ne x^\T u'$ for some $x\in V$, then $c^\T u\ne c^\T u'$.

For the second statement let $v\in\cD\setminus V^\perp$. Every vector of the list has a product with $v$ that is zero or has the sign of $v^\T c$, and not all these products are zero, because the list spans $V$. So $v^\T y$ is nonzero and has the sign of $v^\T c$.
\end{proof}

\begin{lemma}[Reading lemma]\label{lem:read}
Let $V$ be spanned by integer vectors compatible with $c$, let $y$ represent $c$ on $V$, and let $\zeta>dH\norm{J_V}$ be an integer. Then for every $i=1,\dots,d$
\begin{equation}\label{eq:score}
    h_P(\zeta y+J_Ve_i)-h_P(\zeta y)=p^\T J_Ve_i .
\end{equation}
Hence the row vector $m_V=p^\T J_V$ is obtained from $d+1$ values of $h_P$ at integer points. It depends only on $c$ and $V$, and not on the choice of $p$, $y$ or $\zeta$. Its entries have absolute value at most $d\,2^L\norm{J_V}$ and are fractions with denominator at most $\Delta$; they are integers if $P$ is integral.
\end{lemma}

\begin{proof}
We show that $\zeta y$ and $\zeta y+J_Ve_i$ are compatible with $c$; then \eqref{eq:score} follows from Lemma~\ref{lem:compatible}. Let $v\in\cD$. If $v\in V^\perp$, both products with $v$ vanish, because both vectors lie in $V$. Otherwise $v^\T y$ is a nonzero integer with the sign of $v^\T c$, so $\lvert v^\T \zeta y\rvert\ge \zeta$, whereas $\lvert v^\T J_Ve_i\rvert\le dH\norm{J_V}<\zeta$. Thus both products have the sign of $v^\T c$.

If $p'$ is another maximizing vertex, then $p-p'$ is orthogonal to every vector compatible with $c$ by Lemma~\ref{lem:compatible}, hence to $V$, which contains the columns of $J_V$. So $m_V$ does not depend on $p$, and by \eqref{eq:score} it does not depend on $y$ or $\zeta$ either. Finally, $\lvert p^\T J_Ve_i\rvert\le\norm p\,\lVert J_Ve_i\rVert_1\le d\,2^L\norm{J_V}$, and $D_p\,p^\T J_Ve_i$ is an integer with $1\le D_p\le\Delta$, where $D_p=1$ if $P$ is integral.
\end{proof}

\subsection{Finding compatible vectors}\label{sec:finding}

Let $q\in\R^d$ satisfy $\norm q=1$, and suppose that only a rational approximation $a$ of $q$ is known. In the next lemma we show how to find an integer vector $b$ of bounded size that is compatible with $q$ and lies outside a given subspace $V$ if $q$ is sufficiently far from $V$. The algorithm does not use $P$; it guarantees compatibility on the set
\[
   \cT_H=\{v\in\Z^d:\norm v\le H\}
\]
of ``short'' integer vectors, which contains $\cD$. The accuracy required of $a$ depends on how close $q$ may be to $V$ while still guaranteeing that $b$ lies outside $V$. The bound on the size of $b$ depends only on $d$ and $H$.

\begin{lemma}[Short compatible vectors]\label{lem:short-direction}
Let $H\ge1$ be an integer and $0<\varepsilon\le1$ rational. There are an integer $\beta$ (a number of bits), depending only on $d$ and $H$, a rational $\delta>0$, and a polynomial-time algorithm with the following property. Given $a\in\Q^d$ and a spanning list of a rational subspace $V\subseteq\R^d$, it returns $b\in\Z^d$ with $\norm b\le2^{\beta}$ such that for every $q\in\R^d$ with $\norm q=1$ and $\norm{a-q}\le\delta$:
\begin{enumerate}
\item\label{it:sd-compat} $b$ is compatible with $q$ on $\cT_H$;
\item\label{it:sd-outside} if $\dist_\infty(q,V)\ge\varepsilon$, then $b\notin V$.
\end{enumerate}
Moreover, $\beta$ is polynomial in $d$ and $\log(H+1)$, and $\delta$ has encoding length polynomial in $d$, $\log(H+1)$ and the encoding length of $\varepsilon$. The running time of the algorithm is polynomial in $d$, $\log(H+1)$, the encoding length of $\varepsilon$ and that of its input.
\end{lemma}

In the proof we use a decomposition theorem of Frank and Tardos to write a rational vector as a positive combination of a few short integer vectors with quickly decreasing coefficients.

\begin{theorem}[Frank and Tardos~{\cite[Theorem~3.1 and p.~54]{FrankTardos}}]\label{th:ft-decomposition}
Given $w\in\Q^d$ and an integer $m\ge1$, one can compute in polynomial time nonzero integer vectors $r_1,\dots,r_k$, where $k\le d$, and positive rationals $t_1,\dots,t_k$ such that
\[
   w=\sum_{i=1}^kt_ir_i,\qquad
   \norm{r_i}\le2^{d^2+d}m^d\quad(i\le k),\qquad
   \frac{t_i}{t_{i-1}}\le\frac1{m\norm{r_i}}\quad(2\le i\le k).
\]
\end{theorem}

\begin{proof}[Proof of Lemma~\ref{lem:short-direction}]
Let $m=4dH$, $s=2^{d^2+d}m^d$ and $\delta=\varepsilon/(16dH(s+1))$. The algorithm decomposes $a=\sum_{i\le k}t_ir_i$ by Theorem~\ref{th:ft-decomposition}, so that $\norm{r_i}\le s$. The coefficients decrease, since $t_i\le t_{i-1}/(m\norm{r_i})<t_{i-1}$. Let $j$ be the largest index with $t_j\ge\varepsilon/(8(s+1))$, or $j=0$ if there is none; then $t_i\ge\varepsilon/(8(s+1))$ exactly for $i=1,\dots,j$. Let $i^*$ be the smallest index $i\le j$ with $r_i\notin V$, or $i^*=0$ if there is none, and return
\[
   b=\sum_{i\le i^*}(ms)^{i^*-i}r_i .
\]
This is the vector of the preprocessing algorithm of Frank and Tardos~\cite[Section~3]{FrankTardos}, with the sum stopped at $i^*$. All steps take polynomial time. Since $i^*\le d$ and $ms\ge2$, we have
\[\norm b\le s\sum_{i<d}(ms)^i\le2s(ms)^{d-1}.\]
We put $\beta=\lceil\log_2(2s(ms)^{d-1})\rceil$, so that $\norm b\le2^{\beta}$. Since $\log_2s=d^2+d+d\log_2m$, the number $\beta$ is polynomial in $d$ and $\log(H+1)$, and it does not depend on $\varepsilon$. The number $\delta=\varepsilon/(16dH(s+1))$ has encoding length polynomial in $d$, $\log(H+1)$ and the encoding length of $\varepsilon$.

The coefficients $t_i$ decrease fast: since $\norm{r_l}\ge1$ and $t_l\le t_{l-1}/(m\norm{r_l})$, we have $t_l\le t_{l-1}/4$, and so
\begin{equation}\label{eq:tail}
   \sum_{l>i}t_l\norm{r_l}\le\frac1m\sum_{l\ge i}t_l\le\frac4{3m}\,t_i\qquad\text{for every }i\le k.
\end{equation}
Fix $q$ with $\norm q=1$ and $\norm{a-q}\le\delta$.

For property~(\ref{it:sd-compat}), let $v\in\cT_H$; its $\ell_1$-norm satisfies $\lVert v\rVert_1\le dH=m/4$. We show that $v^\T b$ is zero or has the sign of $v^\T q$. If $v$ is orthogonal to $r_1,\dots,r_{i^*}$, then $v^\T b=0$. Otherwise let $i_0\le i^*$ be the smallest index with $v^\T r_{i_0}\ne0$. The integer
\[
   v^\T b=\sum_{i\le i^*}(ms)^{i^*-i}\,v^\T r_i
\]
has the sign of its first nonzero term, because $\lvert v^\T r_i\rvert\le dHs=ms/4$ for every $i$, so the absolute values of the later terms sum to less than $(ms)^{i^*-i_0}$. Thus $\sgn(v^\T b)=\sgn(v^\T r_{i_0})$. For $v^\T a=\sum_it_iv^\T r_i$, the equality $\sgn(v^\T a)=\sgn(v^\T r_{i_0})$ is Lemma~3.2 of~\cite{FrankTardos}. We repeat the argument, because we also need a lower bound on $\lvert v^\T a\rvert$. The first nonzero term $t_{i_0}v^\T r_{i_0}$ has absolute value at least $t_{i_0}$, because $v^\T r_{i_0}$ is a nonzero integer. For the later terms we have $\lvert v^\T r_l\rvert\le\lVert v\rVert_1\norm{r_l}\le\frac m4\norm{r_l}$, and so by \eqref{eq:tail}
\[
   \sum_{l>i_0}t_l\lvert v^\T r_l\rvert\le\frac m4\sum_{l>i_0}t_l\norm{r_l}\le\tfrac13t_{i_0} .
\]
So $\sgn(v^\T a)=\sgn(v^\T r_{i_0})$ and $\lvert v^\T a\rvert\ge\frac23t_{i_0}$. Since $i_0\le j$,
\[
   \lvert v^\T a\rvert\ge\tfrac23t_{i_0}\ge\frac{\varepsilon}{12(s+1)}>dH\delta\ge\lvert v^\T a-v^\T q\rvert ,
\]
so $v^\T q$ has the same sign. So $\sgn(v^\T b)\in\{0,\sgn(v^\T q)\}$ for every $v\in\cT_H$, that is, $b$ is compatible with $q$ on $\cT_H$.

For property~(\ref{it:sd-outside}), let $\dist_\infty(q,V)\ge\varepsilon$, and let $a'=\sum_{i\le j}t_ir_i$ be the part of $a=\sum_{i\le k}t_ir_i$ with the large coefficients. If $j=k$, then $a'=a$. If $j<k$, then $t_{j+1}<\varepsilon/(8(s+1))$ by the choice of $j$, and by \eqref{eq:tail}
\[
   \norm{a-a'}\le\sum_{l>j}t_l\norm{r_l}\le t_{j+1}\norm{r_{j+1}}+\frac4{3m}\,t_{j+1}\le t_{j+1}(s+1)<\frac\varepsilon8 .
\]
In either case $\norm{q-a'}\le\delta+\varepsilon/8<\varepsilon$, and hence $a'\notin V$. Therefore some $r_i$ with $i\le j$ is not in $V$, and so $i^*$, the smallest such index, is at least $1$. By the choice of $i^*$, the vectors $r_1,\dots,r_{i^*-1}$ lie in $V$ and $r_{i^*}$ does not. Since $b$ is the sum of $r_{i^*}$ and an integer combination of $r_1,\dots,r_{i^*-1}$, we get $b\notin V$.
\end{proof}

\section{The construction of the VEF circuit}\label{sec:construction}

The main theorems follow from a theorem about a single polytope. Informally, it says that if a small Boolean circuit computes $h_P(z)$ for all integer objectives $z$ whose entries have a certain polynomial number of bits, then $h_P$ has a small VEF circuit, and hence $P$ has small virtual extension complexity. For integral polytopes the circuit needs no EF-support gate. For polytopes that become integral after scaling by an integer $\Lambda$ of polynomial bit length, a $\mpm$ circuit followed by one multiplication by $1/\Lambda$ suffices (Remark~\ref{rem:common-denominators}).

\begin{theorem}\label{th:bounded}
Let $P\subseteq\R^d$, $d\ge1$, be a nonempty polytope whose vertex coordinates are fractions with numerators and denominators of at most $L$ bits, where $L\ge1$. Let $C$ be a Boolean circuit such that for every input $z\in\Z^d$ with entries of at most $B$ bits, $C$ outputs $h_P(z)$, as a fraction in binary. There is a bivariate polynomial $\mathsf q$, which does not depend on $P$ or $C$, such that the following holds whenever $B\ge\mathsf q(d,L)$:
\begin{enumerate}
\item\label{it:bounded-integral} 
If $P$ is integral, then there is a $\mpm$ circuit that computes $h_P(c)$ for every $c\in\R^d$.
\item\label{it:bounded-general} 
In general, there is a VEF circuit that computes $h_P(c)$ for every $c\in\R^d$. It has the form $c\mapsto h_K(\Phi(c))$, where $\Phi$ is a $\mpm$ circuit and $K$ is the polytope of an EF-support gate, with $\xc(K)$ polynomial in $d$ and $L$.
\end{enumerate}
In both cases the resulting VEF circuit has size polynomial in $d$, $L$ and the size of $C$, and it can be constructed from $C$ and $L$ in polynomial time.
\end{theorem}

\begin{proof}[Proof of Theorem~\ref{th:integral} and of Theorem~\ref{th:rational}(\ref{it:rational-circuit})]
If $d(n)=0$ the support function is zero. Otherwise we need a polynomial bound $L(n)$ on the number of bits of the vertex coordinates. For a rational family it is given. For an integral family, run the algorithm on $e_i$ and $-e_i$ for all $i$. The answers have polynomial length and bound the absolute values of the vertex coordinates, which are integers; so we can choose $L(n)\ge1$ polynomial in $n$ with $2^{L(n)}$ larger than all of them. On integer inputs with entries of at most $\mathsf q(d(n),L(n))$ bits the algorithm runs in time polynomial in $n$, so for fixed $n$ it can be compiled into a Boolean circuit of polynomial size. Now apply Theorem~\ref{th:bounded}.
\end{proof}

We prove Theorem~\ref{th:bounded} in the rest of this section.
Let $\Delta=1$ if $P$ is integral and $\Delta=2^{dL}$ otherwise. Then every vertex $v$ of $P$ satisfies $\norm v\le2^L$, and $D_vv\in\Z^d$ where $D_v$ is the product of the denominators of the coordinates of $v$, which is an integer satisfying $1\le D_v\le\Delta$. These are the assumptions we made in Section~\ref{sec:directions} about $P$, $L$ and $\Delta$, so we can apply the results of that section. We keep the notation of that section:
$\cD=\{D_vD_{v'}(v-v'):\ v,v'\text{ vertices of }P\}$ is the set of scaled differences of vertices, and $H=2^{L+1}\Delta^2$ bounds the infinity norm of its elements; the vector $c\in\R^d$ is the objective for which $h_P(c)$ is to be computed, $p$ is a vertex maximizing $c$, and compatible means compatible with $c$ on $\cD$.

\subsection{Parameters}\label{sec:parameters}

The VEF circuit that we construct for $h_P$ is a chain of $2d+2$ copies of one
subcircuit, the outputs of each copy being inputs of the next. Each copy corresponds to one round of the idealized procedure described below, and we call the subcircuit a \emph{round}
of the circuit as well.
We use the following parameters. Each depends only on $d$, $H$ and the parameters before it.
\begin{itemize}
\item $\beta$ is the exponent in the bound $\norm b\le 2^{\beta}$ of Lemma~\ref{lem:short-direction}.
\item $\kappa=d\,2^{\psi(d,\beta+2)}+1$, where $\psi$ is a polynomial such that in Lemma~\ref{lem:integer-projection} the entries of $J_V$ have at most $\psi(d,\ell)$ bits. Then $1+\norm{J_V}\le\kappa$ for every subspace $V\subseteq\R^d$ spanned by integer vectors of infinity norm at most $2^{\beta}$, and $\log\kappa$ is polynomial in $d$ and $L$.
\item $\varepsilon=1/\kappa$, and $\delta$ is the precision of Lemma~\ref{lem:short-direction} for this $\varepsilon$.
\item $\zeta=dH\kappa+1$ is the multiplier in the value queries, and $\xi=dH2^{\beta}+1$.
\end{itemize}
Since $\log_2H=1+L+2\log_2\Delta\le1+L+2dL$, all of these have bit length polynomial in $d$ and $L$. %

The proof is organized as follows. In Section~\ref{sec:procedure} we describe one ``idealized'' round as a procedure that computes with exact real numbers and, in one step, replaces a real vector by a rational approximation of it, which no circuit can do. In Section~\ref{sec:properties} we isolate the properties of a round on which correctness rests, and show that the idealized procedure has them. Then in Section~\ref{sec:round} we describe the actual round of the VEF circuit. The VEF circuit does not compute the same values as the idealized procedure, but in Section~\ref{sec:correctness} we show that its rounds have the same properties. In Section~\ref{sec:size} we bound the size of the VEF circuit.

\subsection{The idealized procedure}\label{sec:procedure}
The idealized procedure builds up a list $a_1,a_2,\dots$ of integer vectors that are
compatible with~$c$ (Lemma~\ref{lem:procedure}), the 
\emph{generators};
we write $U$ for their span. In each round, from the generators $a_i$, it computes  the integer matrix $J_U$ of Lemma~\ref{lem:integer-projection}, which maps $\R^d$ onto $U$ and 
satisfies $J_Ux=x$ for every $x\in U$. 
Along with the list, it maintains a vector $w\in U$
and the number $\sigma=p^\T w$, where $p$ is a vertex of $P$ that maximizes $c$. The goal is to reach $w=c$, because then $\sigma=p^\T c=h_P(c)$. We can carry out the procedure without knowing $p$. By Lemma~\ref{lem:read} we can compute $p^\T x$ for $x\in U$ from values of $h_P$ at integer points. A round replaces $w$ by $J_Uc$ and then adds a new generator to the list. Initially, the list of generators is empty,
$w=0$ and $\sigma=0$. Once $c\in U$, the next round gives $w=c$. Until then $\dim U$ increases at least in every second round.

We call $q=c-w$ the \emph{residual} and write $\rho=\norm q$ for its infinity norm.
The procedure performs $2d+2$ rounds and then outputs $\sigma$.

\begin{figure}[t]
\centering
\includegraphics{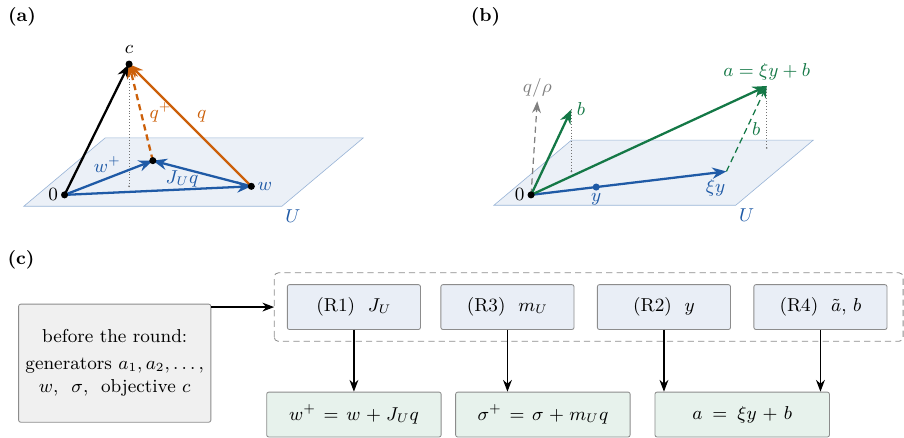}
\caption{One round of the idealized procedure: (a) the update of $w$ and of the residual $q$; (b) the new generator $a=\xi y+b$, which lies outside $U$ exactly when $b$ does; (c) the quantities \tagref{R1}--\tagref{R4} and the results they enter.}
\label{fig:round}
\end{figure}

If $\rho=0$, a round does nothing. Otherwise it computes four quantities from the generators $a_i$ and the vectors $c$ and $w$:
\begin{enumerate}
\item[\tagdef{R1}] The integer matrix $J_U$ of Lemma~\ref{lem:integer-projection}.
\item[\tagdef{R2}] The sum $y=\sum_ia_i$ of the generators. It is an integer vector in $U$ that \emph{represents $c$ on $U$} (Definition~\ref{def:represents}, Lemma~\ref{lem:represents}(\ref{it:rep-sum})): 
$\sgn(v^\T y)=\sgn(v^\T c)$ for every $v\in\cD\setminus U^\perp$. 
\item[\tagdef{R3}] The row vector $m_U$ whose $i$-th entry is
\[
    h_P(\zeta y+J_Ue_i)-h_P(\zeta y),\qquad i=1,\dots,d .
\]
By the Reading lemma (Lemma~\ref{lem:read}), $m_U=p^\T J_U$. 
To compute $m_U$ we evaluate $h_P$ at $\zeta y$ and at $\zeta y+J_Ue_i$ for $i=1,\ldots,d$.
The Boolean circuit~$C$ performs these $d+1$ evaluations. This is the only step that uses~$C$.
\item[\tagdef{R4}] A rational vector $\tilde a$ with $\norm{\tilde a-q/\rho}\le\delta$, and the integer vector $b$ that the algorithm of Lemma~\ref{lem:short-direction} returns for $\tilde a$ and the columns of $J_U$, which span $U$.
\end{enumerate}
The round then replaces $w$ and $\sigma$ by
\begin{equation}\label{eq:ideal}
   w^+=w+J_Uq,\qquad \sigma^+=\sigma+m_Uq,
\end{equation}
and adds $a=\xi y+b$ to the list as the next generator (Figure~\ref{fig:round}). Since $w\in U$, the new vector is $w^+=J_Uc$, and the number added to $\sigma$ is $m_Uq=p^\T J_Uq$, the product of $p$ with the vector added to $w$.

\emph{The vector $b$.} The vector $b$ is a coarse integer image of the residual $q=c-w$, and Lemma~\ref{lem:short-direction} gives its three properties. \setcounter{inlineitem}{0}\inlineitem{it:b-short}~$\norm b\le2^{\beta}$.
\inlineitem{it:b-compatible}~It is compatible with $q$ on $\cD$: for every $v\in\cD$ the number $v^\T b$ is zero or has the sign of $v^\T q$. Since $v^\T b=0$ is allowed when $v^\T q\ne0$, the vector $b$ can be computed from an approximation of $q/\rho$. \inlineitem{it:b-outside}~It does not lie in $U$, provided that $\dist_\infty(q,U)\ge\varepsilon\rho$, that is, provided that the distance of the residual $q$ from $U$ is at least a fixed fraction of its length. Some such condition is needed: $b$ is computed from an approximation of $q/\rho$, and if $q$ is very close to $U$ relative to its length, the approximation does not show that $q\notin U$.

\emph{The new generator.} Every generator must be compatible with $c$, whereas $b$ is compatible with $q$ by~(\ref{it:b-compatible}), but not necessarily with $c$. The procedure therefore appends $a=\xi y+b$ to the list, and not $b$. Since $y\in U$, the vector $a$ lies in $U$ exactly when $b$ does, so property~(\ref{it:b-outside}) of $b$ carries over to $a$. And $a$ is compatible with $c$, as Lemma~\ref{lem:newdir} shows.

The new generator $a$ is computed from the residual $q$ before the update, and it may therefore lie in $U$. But after the update the residual $q^+=q-J_Uq$ satisfies $\dist_\infty(q^+,U)\ge\varepsilon\norm{q^+}$ (Lemma~\ref{lem:far}). So if $\dim U$ does not increase in a round, then it increases in the next one.

\subsection{Correctness of the idealized procedure}\label{sec:properties}

No circuit can compute the same vector $w$ and the same generators as the idealized procedure: every wire of a circuit is a continuous function of $c$, and the vector $b$ of \tagref{R4} is not. We therefore isolate the properties of a round on which correctness rests, and derive correctness from these properties alone. In Section~\ref{sec:round} we modify the procedure so that its values can be computed by a VEF circuit, and in Section~\ref{sec:correctness} we show that the modified rounds still have these properties.

A \emph{state} 
consists of a vector $w\in\R^d$, a real number $\sigma$, 
a list of generators, some of which are \emph{active}, and the subspace $U$ spanned by the active generators. In the idealized procedure all generators are active; in the VEF circuit only some of them will be (Section~\ref{sec:round}).
In this section, we represent a \emph{round} by an ordered pair of states: the state before the round and the state after it.
The rounds of a sequence are \emph{consecutive} if the state after each round is the state before the next. We write $w,\sigma,q,\rho,U$ for the quantities 
before a round and $w^+,\sigma^+,q^+,\rho^+,U^+$ for their values 
after it, where $q=c-w$ and $\rho=\norm q$.

We shall prove the following invariants for the 
idealized procedure and, in Section~\ref{sec:correctness}, for the VEF circuit. 
Before and after every round,
\begin{enumerate}
\item[\tagdef{I1}] every generator is compatible with $c$;
\item[\tagdef{I2}] if $\rho>0$, then $w\in U$;
\item[\tagdef{I3}] $\sigma=p^\T w$.
\end{enumerate}
Moreover, every round 
has the following three properties.
\begin{enumerate}
\item[\tagdef{P1}] \emph{Monotone.} If $\rho=0$, then $w^+=w$ and $\sigma^+=\sigma$. If $\rho>0$ and $\rho^+>0$, then $U\subseteq U^+$.
\item[\tagdef{P2}] \emph{Projection.} If $\rho>0$, $\rho^+>0$ and $U^+=U$, then $\dist_\infty(q^+,U^+)\ge\varepsilon\rho^+$.
\item[\tagdef{P3}] \emph{Growth.} If $\rho>0$, $\rho^+>0$ and $\dist_\infty(q,U)\ge\varepsilon\rho$, then 
$U\subsetneq U^+$.
\end{enumerate}
Suppose the residual is nonzero before and after a round that leaves $U$ unchanged. By \tagref{P2}, the new residual $q^+$ is at distance at least $\varepsilon\lVert q^+\rVert_\infty$ from $U$. By \tagref{P3}, $\dim U$ increases in the next round if its residual remains nonzero. To prove correctness we need only \tagref{I3} and \tagref{P1}--\tagref{P3}. We use \tagref{I1} and \tagref{I2} to establish these properties.
\begin{lemma}\label{lem:progress}
Suppose that each of $2d+2$ consecutive rounds 
has the properties \tagref{P1}--\tagref{P3}, and that \tagref{I3} holds after the last of them. Then after the last round, $w=c$ and $\sigma=h_P(c)$.
\end{lemma}

\begin{proof}
For $1\le k\le2d+2$ we write $w_k$, $q_k$, $\rho_k$, $U_k$ for $w$, $q$, $\rho$, $U$ before round $k$, and $w_k^+$, $q_k^+$, $\rho_k^+$, $U_k^+$ for the same objects after round $k$. The rounds are consecutive, so the state after round $k$ is the state before round $k+1$; hence $w_k^+=w_{k+1}$, and likewise for $q$, $\rho$ and $U$.

Suppose that $\rho_{2d+2}^+>0$. If $\rho_k=0$ for some $k$, then $w_k^+=w_k$ by \tagref{P1}, and so $\rho_k^+=0$; repeating this for the following rounds gives $\rho_{2d+2}^+=0$, a contradiction to $\rho_{2d+2}^+>0$. Hence $\rho_k>0$ and $\rho_k^+>0$ for every $k$. By \tagref{P1},
\[
    U_1\subseteq U_2\subseteq\dots\subseteq U_{2d+2}\subseteq U_{2d+2}^+ .
\]
Let $1\le k\le2d+1$ and suppose that $U_k^+=U_k$. Then \tagref{P2} for round $k$ gives
\[
    \dist_\infty(q_k^+,U_k^+)\ge\varepsilon\rho_k^+ .
\]
Since $q_k^+=q_{k+1}$, $U_k^+=U_{k+1}$ and $\rho_k^+=\rho_{k+1}$, this is the hypothesis of \tagref{P3} for round $k+1$, which gives $U_{k+1}\subsetneq U_{k+1}^+$. So $\dim U_{k+1}^+>\dim U_k$, whether $U_k^+=U_k$ or not. Applying this to $k=1,3,\dots,2d+1$, we get $\dim U_{2d+2}^+\ge d+1$, which is impossible for a subspace of $\R^d$. Hence $\rho_{2d+2}^+=0$, that is, $w=c$ after the last round, and $\sigma=p^\T c=h_P(c)$ by \tagref{I3}.
\end{proof}

The next two lemmas are used to prove \tagref{P2}, \tagref{P3} and \tagref{I1}, both for the idealized procedure here and for the VEF circuit in Section~\ref{sec:correctness}.

\begin{lemma}\label{lem:far}
Let $V\subseteq\R^d$ be a rational subspace with $1+\norm{J_V}\le\kappa$, let $x\in\R^d$ and $x^+=x-J_Vx$. Then $\dist_\infty(x^+,V)\ge\varepsilon\norm{x^+}$.
\end{lemma}

\begin{proof}
Since $J_V$ maps $\R^d$ into $V$ and $J_Vu=u$ for every $u\in V$, we 
have $J_VJ_V=J_V$ and therefore $J_Vx^+=J_V(x-J_Vx)=0$. Hence $x^+=(I-J_V)(x^+-u)$ for every $u\in V$, and 
by properties of the infinity norm, $\norm{x^+}\le(1+\norm{J_V})\norm{x^+-u}\le\kappa\norm{x^+-u}$. As $\varepsilon=1/\kappa$, this gives $\norm{x^+-u}\ge\varepsilon\norm{x^+}$ for every $u\in V$, which is the claim.
\end{proof}

\begin{lemma}\label{lem:newdir}
Let $V$ be spanned by integer vectors compatible with $c$, and let $y$ be a vector that represents $c$ on $V$ (Definition~\ref{def:represents}). 
Let $w\in V$ with $w\ne c$, let $q=c-w$ and $\rho=\norm q$, and let $\tilde a\in\Q^d$ satisfy $\norm{\tilde a-q/\rho}\le\delta$. Let $b$ be the vector returned by the algorithm of Lemma~\ref{lem:short-direction} for $\tilde a$ and a spanning list of $V$, and let 
$a=\xi y+b$. Then
\begin{enumerate}
\item $\norm b\le2^{\beta}$,
\item\label{it:newdir-compat} $a$ is an integer vector compatible with $c$,
\item\label{it:newdir-notin} if $\dist_\infty(q,V)\ge\varepsilon\rho$, then $a\notin V$.
\end{enumerate}
\end{lemma}

\begin{proof}
We apply Lemma~\ref{lem:short-direction} for the parameters $H$, $\varepsilon$ and $\delta$ of Section~\ref{sec:parameters}, with $\tilde a$ in the role of its vector $a$ and $q/\rho$ in the role of its vector $q$. This is possible because $\norm{q/\rho}=1$ and $\norm{\tilde a-q/\rho}\le\delta$. Thus $\norm b\le2^{\beta}$, and $b$ is compatible with $q/\rho$ on 
$\cT_H$, the set of all integer vectors of infinity norm at most $H$. Multiplying $q/\rho$ by the positive number $\rho$ does not change any sign, so $b$ is also compatible with $q$ on $\cT_H$. Recall from Section~\ref{sec:directions} that $\cD=\{D_uD_{u'}(u-u'):\ u,u'\text{ vertices of }P\}$, where $D_u$ is a positive integer with $D_uu\in\Z^d$, and that the elements of $\cD$ are integer vectors of infinity norm at most $H$. So $\cD\subseteq\cT_H$, and $b$ is compatible with $q$ on $\cD$.

The vector $a=\xi y+b$ is an integer vector, because $\xi$ is an integer and $y$ and $b$ are integer vectors. To show that $a$ is compatible with $c$, we have to show that
$\sgn(v^\T a)\in\{0,\sgn(v^\T c)\}$ for every $v\in\cD$.

Consider first $v\notin V^\perp$. Then $v^\T s\ne0$ for one of the vectors $s$ that span $V$. As $s$ is compatible with $c$, the sign of $v^\T s$ is zero or the sign of $v^\T c$. It is not zero, so $v^\T c\ne0$. Because $y$ represents $c$ on $V$, the number $v^\T y$ has the sign of $v^\T c$, so it is not zero. It is an integer, because $v$ and $y$ are integer vectors. Hence $\lvert v^\T y\rvert\ge1$. Since $\norm v\le H$ and $\norm b\le2^{\beta}$, we have $\lvert v^\T b\rvert\le dH2^{\beta}<\xi$ by the choice of $\xi$. So $v^\T a=\xi v^\T y+v^\T b$ has the sign of $v^\T y$,
which is that of $v^\T c$.

Now consider $v\in V^\perp$. Then $v^\T y=0$ and $v^\T w=0$, because $y$ and $w$ lie in $V$. Hence $v^\T a=\xi v^\T y+v^\T b=v^\T b$ and $v^\T q=v^\T c-v^\T w=v^\T c$. 
Exploiting the compatibility of $b$ with $q$ on $\cD$, we conclude that
$\sgn(v^\T a)=\sgn(v^\T b)\in \{0,\sgn(v^\T q) \} = \{0, \sgn(v^\T c)\}$.
This proves the first two statements.

If $\dist_\infty(q,V)\ge\varepsilon\rho$, then $\dist_\infty(q/\rho,V)\ge\varepsilon$, so $b\notin V$ by Lemma~\ref{lem:short-direction}, and $a\notin V$ because $y\in V$.
\end{proof}

\begin{lemma}\label{lem:procedure}
In the idealized procedure, the invariants \tagref{I1}--\tagref{I3} hold before and after every round, and every round 
has properties \tagref{P1}--\tagref{P3}.
\end{lemma}

\begin{proof}
We prove the following auxiliary statement along with \tagref{I1}--\tagref{I3} and \tagref{P1}--\tagref{P3}:
\begin{enumerate}
\item[\tagdef{S}] $U$ is spanned by integer vectors of infinity norm at most $2^{\beta}$.
\end{enumerate}
Recall from Section~\ref{sec:parameters} that $\kappa$ is an upper bound on $1+\norm{J_V}$ for every subspace $V$ spanned by integer vectors of infinity norm at most $2^{\beta}$. So \tagref{S} implies $1+\norm{J_U}\le\kappa$.

The proof is by induction on the rounds. Before the first round, the list of generators is empty, $w=0$, $\sigma=0$ and $U=\{0\}$, so \tagref{I1}--\tagref{I3} and \tagref{S} hold. Now consider any round, and assume that \tagref{I1}--\tagref{I3} and \tagref{S} hold before it. We show that they hold after it, and that the round has properties \tagref{P1}--\tagref{P3}.

Recall that $q=c-w$ and $\rho=\norm q$. If $\rho=0$, the round changes nothing. Then \tagref{I1}--\tagref{I3} and \tagref{S} hold after it, and $w^+=w$ and $\sigma^+=\sigma$, as \tagref{P1} requires; 
the second part of \tagref{P1} and the properties \tagref{P2} and \tagref{P3} hold vacuously if $\rho=0$. 

Assume now that $\rho>0$. By \tagref{I1}, the generators spanning $U$ are compatible with $c$, so their sum $y$ represents $c$ on $U$ (Lemma~\ref{lem:represents}(\ref{it:rep-sum})). By \tagref{S}, we have $1+\norm{J_U}\le\kappa$, and by \tagref{I2}, $w\in U$.

\emph{Invariant \tagref{I1} and statement \tagref{S}.} Lemma~\ref{lem:newdir} applies with $V=U$ to the vectors $\tilde a$ and $b$ of \tagref{R4}. So the new generator $a=\xi y+b$ is an integer vector compatible with $c$, which is
the invariant \tagref{I1}, and $\norm b\le2^{\beta}$. Since $y\in U$,
the new span is $U^+=U+\R a=U+\R b$, so \tagref{S} holds for $U^+$.

\emph{Invariant \tagref{I2}.} The vector $w^+=w+J_Uq$ lies in 
$U\subseteq U^+$, so \tagref{I2} holds.

\emph{Invariant \tagref{I3}.} Since $\zeta=dH\kappa+1>dH\norm{J_U}$, 
the assumptions of Lemma~\ref{lem:read} are
satisfied for $V=U$, $y$, $c$ and $\zeta$, and thus, the row vector of \tagref{R3} is $m_U=p^\T J_U$. 
With the assignment \eqref{eq:ideal} and $\sigma=p^\T w$, we get
\[
   \sigma^+=\sigma+m_Uq=p^\T w+p^\T J_Uq=p^\T w^+ .
\]

\emph{Property \tagref{P1}.} The case $\rho=0$ was treated above. For $\rho>0$ we see that $U\subseteq U^+$.

\emph{Property \tagref{P2}.} By \eqref{eq:ideal}, $q^+=q-J_Uq$. So Lemma~\ref{lem:far}, applied with $V=U$ and $x=q$, gives $\dist_\infty(q^+,U)\ge\varepsilon\rho^+$. If $U^+=U$, this is the inequality $\dist_\infty(q^+,U^+)\ge\varepsilon\rho^+$ of \tagref{P2}.

\emph{Property \tagref{P3}.} If $\dist_\infty(q,U)\ge\varepsilon\rho$, then $a\notin U$ by Lemma~\ref{lem:newdir}, and so 
$U\subsetneq U+\R a=U^+$.
\end{proof}

The idealized procedure performs $2d+2$ consecutive rounds. Therefore, by Lemmas~\ref{lem:procedure} and~\ref{lem:progress}, the residual $q=c-w$ vanishes after the last round and the procedure outputs $h_P(c)$.

\subsection{One round as a VEF circuit}\label{sec:round}

As noted at the beginning of 
Section~\ref{sec:properties}, the idealized procedure cannot be carried out by a circuit as it stands, because every wire of a circuit is a continuous function of $c$. The source of the discontinuity is 
the computation \tagref{R4}, where the real vector $q/\rho$, with $q=c-w$ and $\rho=\norm q$, is replaced by a rational approximation $\tilde a$.
This is a rounding, and as $c$ varies, $\tilde a$ changes by jumps. 
The integer vector $b$, which is computed from $\tilde a$, jumps with it, and so does the new generator $a=\xi y+b$. 
Thus, in the following rounds, the quantities computed from the generators,
namely $y$, $J_U$ and $m_U$, jump as well, and consequently so do $w$ and
$\sigma$.

Of these quantities, $w$ and $\sigma$ are real wires in the VEF circuit, so they must not jump. 
The others, such as $b$, $y$, $J_U$ and $m_U$, take only rational values and
depend on~$c$; since a function 
of~$c\in \R^d$ 
with rational values is continuous only if it is constant,
these quantities have to jump in the VEF circuit as well.
This is compatible with the continuity of the wires, 
because the circuit carries the rational quantities not as numbers but through their bits
encoded at a scale~$g$
(Section~\ref{sec:scaled}), that is, wires of value $g\chi$. We choose the scale $g$ so that it decreases continuously to zero wherever the bit $\chi$ jumps.

\medskip

\emph{Rounding.} 
The VEF circuit replaces the rounding in \tagref{R4} of the
idealized procedure as follows. The circuit rounds $q/\rho$ to a point of a grid and encodes the rounded vector $\tilde a$ at a scale that is at most $\rho$ and that decreases continuously to zero as a coordinate of $q/\rho$ approaches 
a grid line where the rounding jumps. With a single grid, the scale would be close to zero whenever a coordinate of $q/\rho$ is close to a grid line. The new generator computed from $\tilde a$ would then be encoded at a scale close to zero, so it would not become active and would not extend $U$. The circuit therefore uses $d+1$ shifted grids (Lemma~\ref{lem:grids}): each shift gives its own vector $\tilde a$ at its own scale, and for every value of $q/\rho$ at least one shift has the full scale $\rho$. From each $\tilde a$ the circuit computes a vector $b$ and a new generator. A round therefore creates not one new generator but several, each encoded at a scale of its own, and at least one of them at the full scale. The scale at which a generator is encoded is called its \emph{capacity}, to emphasize that it limits the real numbers by which the generator can be multiplied: by Lemma~\ref{lem:held} their absolute value must be at most this scale.

\medskip

\emph{Shares.} 
The coordinates of the residual $q$ have absolute value at most $\rho$, 
so the generators with capacity at least $\rho$, and the integers computed from them, such as the entries of $J_U$, can be multiplied by every coordinate of the residual $q$.
These are the active generators, and in the VEF circuit $U$ is their span.

If the circuit computed $J_Uq$, as the idealized procedure
does, the result would change by a jump when a capacity crosses $\rho$: a generator would become active or stop being active, and $J_U$ would become a different matrix. 
This would be a second source of discontinuity, created by the capacities themselves. The circuit therefore divides the residual $q$ into several parts, called \emph{shares}, $q=\sum_rQ_r$ (Lemma~\ref{lem:shares}), and computes $J_{W_r}Q_r$ for each share, with a subspace $W_r$ of its own. The subspace $W_r$ is spanned by the active generators and by some generators whose capacity is a little below $\rho$, so $U\subseteq W_r$. As $c$ varies and the capacity of such a generator decreases relative to $\rho$, the shares for which it is one of the spanning generators shrink continuously to zero. So when the generator drops out and $J_{W_r}$ changes, the share $Q_r$ is zero.

In the same way the circuit computes $m_{W_r}Q_r$ for each share, where $m_{W_r}=p^\T J_{W_r}$ is the row vector of \tagref{R3} for the subspace $W_r$. Both $J_{W_r}$ and $m_{W_r}$ are encoded at a scale that is at least $\norm{Q_r}$, so the products $J_{W_r}Q_r$ can be computed by Lemma~\ref{lem:held}. 
The products $m_{W_r}Q_r$ can be computed by Lemma~\ref{lem:held} or Lemma~\ref{lem:rational-readout}, depending on whether $P$ is integral or not. The real wires $w$ and $\sigma$ change by $\sum_rJ_{W_r}Q_r$ and $\sum_rm_{W_r}Q_r$, and they are continuous functions of $c$.

\medskip

If there is only one share, then this share is $q$ itself and its subspace is $U$, so the round changes $w$ and $\sigma$ exactly as the round of the idealized procedure does. In general it does not, but it always has properties \tagref{P1}--\tagref{P3}; this is Lemma~\ref{lem:invariants}.

\paragraph{The state of the VEF circuit.} We now describe the VEF circuit precisely. A \emph{record} consists of a wire of value $\gamma\ge0$ and an integer vector $a\in\Z^d$ encoded at scale $\gamma$. The number $\gamma$ is the \emph{capacity} of the record, and a record with capacity zero is \emph{empty}: all its wires are zero. Between rounds the VEF circuit carries
\begin{itemize}
\item the vector $w\in\R^d$ and the number $\sigma\in\R$, as real wires;
\item a list of records.
\end{itemize}
This is a state in the sense of Section~\ref{sec:properties}, which consists of $w$, $\sigma$, a list of generators, some of them active, and the subspace $U$ spanned by the active generators. In the VEF circuit, the generators are the vectors of the records with positive capacity. A record is \emph{active} if its capacity is positive and at least $\rho$, and the active generators are the vectors of the active records. So the subspace is
\[
   U=\spn\{a:\ (a,\gamma)\text{ a record with }\gamma>0\text{ and }\gamma\ge\rho\} .
\]
Here $q=c-w$ and $\rho=\norm q$, as before. With these definitions the $2d+2$ rounds of the VEF circuit are consecutive rounds in the sense of Section~\ref{sec:properties}.

Initially $w=0$, $\sigma=0$ and the list of records is empty. 
Each round appends $(d+1)^3$ records (some of them possibly empty) to the
list, so the number of records at any time is fixed in advance.
The output of the VEF circuit is the value of $\sigma$ after the last round.

A round computes four things: the shares $Q_r$ of the residual $q$ with their subspaces $W_r$, the new vector $w^+$, the new number $\sigma^+$, and the new records. We treat them in this order.

\paragraph{The shares.} The round begins by multiplying the capacity of every record, and with it all wires that encode the vector of the record, by $\kappa+1$ (Lemma~\ref{lem:held}(\ref{it:held-scale})). We call the new capacities \emph{raised}.
The capacities are raised so that every record that is active before the round is still active after it, which gives $U\subseteq U^+$ as \tagref{P1} requires: an active record has capacity at least $\rho$, and after the round it needs capacity at least $\rho^+$. Since the residual
$q$ can grow by a factor of at most~$\kappa$ in a round
(Lemma~\ref{lem:invariants}), multiplication by $\kappa+1$ suffices.

Then the round divides the residual 
$q$ into the shares. There is one share for each dimension $r=0,\dots,d$: the share $Q_r$ is the part of $q$ whose subspace $W_r$ has dimension $r$, and it may be zero. The next lemma gives, besides the shares $Q_r$, what the rest of the round needs for each of them: a number $G_r\ge\norm{Q_r}$, the matrix $J_{W_r}$ of its subspace, and integer vectors $y_{rj}$ that take the role of the vector $y$ of the idealized procedure, one for each shift $j=0,\dots,d$ of a grid.

\begin{lemma}[Shares]\label{lem:shares}
There is a $\mpm$ circuit that takes $c$, $w$ and the records with their raised
capacities as input and outputs $q=c-w$, $\rho=\norm q$ and, for every
$r=0,\dots,d$,
\begin{itemize}
\item a wire $G_r\ge0$ and a vector $Q_r\in\R^d$,
\item an integer matrix $J_{W_r}$ encoded at scale $G_r$, where $W_r$ is the
  subspace described in item~\ref{it:shares-W},
\item for each $j=0,\dots,d$, a wire $g_{rj}\in[0,G_r]$ and an integer vector
  $y_{rj}$ encoded at scale $g_{rj}$,
\end{itemize}
with the following properties.
\begin{enumerate}
\item\label{it:shares-sum} \emph{Shares.} The vectors $Q_r$, called the
  \emph{shares} of the residual~$q$, add up to~$q$, and $G_r$ bounds the
  $r$-th share:
  \begin{equation}\label{eq:groups}
    \sum_rG_r=\rho,\qquad\sum_rQ_r=q,\qquad\norm{Q_r}\le G_r .
  \end{equation}
\item\label{it:shares-W} \emph{Subspaces.} For every $r$ with $G_r>0$,
  $J_{W_r}$ is the matrix of Lemma~\ref{lem:integer-projection} for a subspace $W_r$ of
  dimension~$r$, and there is a number $\tau_r$ with
  $\kappa\rho<\tau_r\le(\kappa+1)\rho$ such that $W_r$ is the span of the
  vectors of the records with raised capacity at least~$\tau_r$.
\item\label{it:shares-y} \emph{Representing vectors.} For every $r$, at least
  one $j$ has $g_{rj}=G_r$. If $g_{rj}>0$, then $y_{rj}\in W_r$; and if moreover
  the invariant \tagref{I1} holds and $1+\norm{J_{W_r}}\le\kappa$, then $y_{rj}$
  represents $c$ on $W_r$.
\item\label{it:shares-size} \emph{Size.} If there are $n$ records and their
  vectors have infinity norm at most $2^\mu$, then
  $\norm{y_{rj}}\le\norm{J_{W_r}}\,(d+1)(4dH\kappa+1)(2n2^\mu+3)$ for all $r$
  and~$j$.
\end{enumerate}
\end{lemma}

\begin{proof}
The circuit computes $q=c-w$ and $\rho=\max_i\max\{-q_i,q_i\}$. 
Then the residual $q$ is cut into pieces, one for each interval between two consecutive raised capacities.

\emph{Layers.} Let $n$ be the number of records, and let $\gamma_s$ denote the raised capacity of the $s$-th record, $s=1,\dots,n$. For every $s$ let $\bar\gamma_s=\min\{\max\{\gamma_s,\kappa\rho\},(\kappa+1)\rho\}$ be the number in the interval $[\kappa\rho,(\kappa+1)\rho]$ that is nearest to $\gamma_s$. Sort $\bar\gamma_1,\dots,\bar\gamma_n$ together with the two ends of the interval, using a sorting network of maxima and minima, and denote the sorted numbers by $\theta_0,\dots,\theta_{n+1}$:
\[
    \kappa\rho=\theta_0\le\theta_1\le\dots\le\theta_{n+1}=(\kappa+1)\rho .
\]
For $t=1,\dots,n+1$, the $t$-th \emph{layer} is the interval $[\theta_{t-1},\theta_t]$, and we write $g_t=\theta_t-\theta_{t-1}$ for its length. For $u\ge0$ let
$[q;u]$ be the vector obtained from $q$ by replacing every coordinate $q_i$ by the nearest number in $[-u,u]$, that is, by $\min\{\max\{q_i,-u\},u\}$. The $t$-th \emph{slice} of the residual $q$ is the vector
\[
   q^{(t)}=[q;\theta_t-\kappa\rho]-[q;\theta_{t-1}-\kappa\rho],\qquad t=1,\dots,n+1 .
\]
Since $\theta_0-\kappa\rho=0$ and $\theta_{n+1}-\kappa\rho=\rho=\norm q$, we have $[q;0]=0$ and $[q;\rho]=q$, so the slices add up to $q$. And every coordinate of $[q;u]$ changes by at most $g_t$ when $u$ increases from $\theta_{t-1}-\kappa\rho$ to $\theta_t-\kappa\rho$. Hence
\begin{equation}\label{eq:slices}
    \sum_tg_t=\rho,\qquad\sum_tq^{(t)}=q,\qquad\norm{q^{(t)}}\le g_t .
\end{equation}
For each layer $t$ we define a subspace $V_t$ as the span of the vectors of the records with raised capacity 
at least $\theta_t$.
We say that these records are \emph{selected} for layer $t$. Since $\theta_1\le\dots\le\theta_{n+1}$, a record selected for a layer is selected for all layers below it, so
\begin{equation}\label{eq:nested}
    V_1\supseteq V_2\supseteq\dots\supseteq V_{n+1} .
\end{equation}
The computations for layer $t$ in the next step are Boolean computations, and by Lemma~\ref{lem:held}(\ref{it:held-boolean}) all their input bits must be encoded at one scale. The vectors of the records are encoded at possibly different scales, the vector of record $s$ at scale $\gamma_s$. For layer $t$ we want to use the scale $g_t$: since $\norm{q^{(t)}}\le g_t$, a bit encoded at this scale can be multiplied by the coordinates of the slice $q^{(t)}$. So from every wire $B\in\{0,\gamma_s\}$ that encodes a bit of record $s$ we form the wire
\[
    B'=\min\{g_t,\pos{B-\theta_{t-1}}\} .
\]
We claim that $B'$ encodes the same bit at scale $g_t$ if record $s$ is selected for layer $t$, and that $B'=0$ if it is not.

For the proof we first show that either $\gamma_s\le\theta_{t-1}$ or $\gamma_s\ge\theta_t$. A raised capacity $\gamma_s$ outside the interval $[\kappa\rho,(\kappa+1)\rho]$ lies outside every layer, because the layers are contained in this interval. A raised capacity $\gamma_s$ inside the interval equals $\bar\gamma_s$, which is one of the sorted numbers $\theta_0,\dots,\theta_{n+1}$, so it does not lie strictly between two consecutive ones.

If record $s$ is selected for layer $t$, then $\gamma_s\ge\theta_t$. For $B=\gamma_s$ we get $B-\theta_{t-1}\ge\theta_t-\theta_{t-1}=g_t$, so $B'=g_t$; for $B=0$ we get $B-\theta_{t-1}\le0$, so $B'=0$. If record $s$ is not selected, then $\gamma_s<\theta_t$ and therefore $\gamma_s\le\theta_{t-1}$. In this case $B\le\gamma_s\le\theta_{t-1}$, so $B'=0$.

For each layer $t$, the wires $B'$ encode at scale $g_t$ a list of integer vectors, one for each of the $n$ records: the vector of the record if it is selected for layer $t$, and the zero vector otherwise. Recall that $V_t$ is the span of the vectors of the records selected for layer $t$; so this list spans $V_t$. The rank of the list, which is $\dim V_t$, and the matrix $J_{V_t}$ can be computed from it in polynomial time (Lemma~\ref{lem:integer-projection}). Hence there is a Boolean circuit of polynomial size (Section~\ref{sec:circuits}) that outputs for every $r=0,\dots,d$ a bit that is $1$ exactly when $\dim V_t=r$, and the entries of $J_{V_t}$. By Lemma~\ref{lem:held}(\ref{it:held-boolean}) these outputs are obtained at scale $g_t$.

\begin{figure}[t]
\centering
\includegraphics{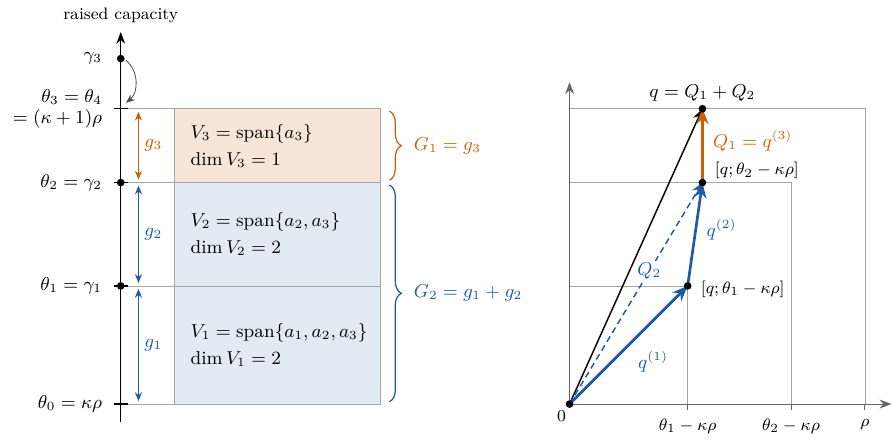}
\caption{The layers for three records (left), and the slices $q^{(t)}$ and the shares $Q_r$ of a residual $q\in\R^2$ (right). Slices of layers with equal $\dim V_t$ add up to one share.}
\label{fig:shares3d}
\end{figure}

\emph{Shares.} The slices of all layers $t$ with $\dim V_t=r$ are added up to one share (Figure~\ref{fig:shares3d}): for $r=0,\dots,d$ let
\[
    G_r=\sum_{t:\,\dim V_t=r}g_t,\qquad
    Q_r=\sum_{t:\,\dim V_t=r}q^{(t)} .
\]
The circuit computes these sums as follows. Let $B_{tr}\in\{0,g_t\}$ be the wire that encodes at scale $g_t$ the bit that is $1$ exactly when $\dim V_t=r$. Then
\[
    G_r=\sum_{t=1}^{n+1}B_{tr},\qquad
    Q_r=\sum_{t=1}^{n+1}\sel(B_{tr},q^{(t)}) ,
\]
where the select operation \eqref{eq:sel} is applied to every coordinate of $q^{(t)}$. Recall that $\sel(B,x)=\chi x$ if the wire $B$ encodes the bit $\chi$ at scale $g$ and $\lvert x\rvert\le g$. Since $B_{tr}$ encodes its bit at scale $g_t$ and $\norm{q^{(t)}}\le g_t$ by \eqref{eq:slices}, the term $\sel(B_{tr},q^{(t)})$ is $q^{(t)}$ if $\dim V_t=r$ and zero otherwise.

For property~(\ref{it:shares-sum}), every layer $t$ has exactly one $r$ with $\dim V_t=r$. So by \eqref{eq:slices}
\[
    \sum_rG_r=\sum_tg_t=\rho,\qquad\sum_rQ_r=\sum_tq^{(t)}=q .
\]
By the triangle inequality and \eqref{eq:slices},
\[
    \norm{Q_r}\le\sum_{t:\,\dim V_t=r}\norm{q^{(t)}}\le\sum_{t:\,\dim V_t=r}g_t=G_r .
\]

\emph{Subspaces.} Since $V_1\supseteq\dots\supseteq V_{n+1}$ by \eqref{eq:nested}, and nested subspaces of the same dimension are equal, all layers $t$ with $\dim V_t=r$ have the same subspace $V_t$. We denote it by $W_r$.

The matrix $J_{W_r}$ is obtained from the matrices $J_{V_t}$ in the same way as the share $Q_r$ from the slices. If the wire $B$ encodes a bit of $J_{V_t}$ at scale $g_t$, then $\min\{B,B_{tr}\}$ encodes the same bit at scale $g_t$ if $\dim V_t=r$, and is zero otherwise. Since $J_{V_t}=J_{W_r}$ for all layers $t$ with $\dim V_t=r$, the sum of these wires over all layers $t$ encodes the corresponding bit of $J_{W_r}$ at scale $G_r$ (Lemma~\ref{lem:held}(\ref{it:held-merge})). If $G_r=0$, then all wires $B_{tr}$ are zero, and so are $Q_r$ and the wires that encode $J_{W_r}$.

For property~(\ref{it:shares-W}) suppose $G_r>0$. Since $G_r=\sum_{t:\,\dim V_t=r}g_t$, at least one layer $t$ with $\dim V_t=r$ has length $g_t>0$. For such a layer $t$ let $\tau_r=\theta_t$. By the definition of $V_t$, the subspace $W_r=V_t$ has dimension $r$ and is the span of the vectors of the records with raised capacity at least $\tau_r$. Moreover $\tau_r\le\theta_{n+1}=(\kappa+1)\rho$, and $\tau_r>\theta_{t-1}\ge\theta_0=\kappa\rho$ because the layer has positive length.

\emph{Representing vectors.} The Reading lemma (Lemma~\ref{lem:read}) will be applied to $W_r$, and for this we need a vector that represents $c$ on $W_r$ and is encoded at a single scale. Recall that for each layer $t$ the wires $B'$ encode at scale $g_t$ a list of $n$ integer vectors, one for each record: the vector of the record if it is selected for layer $t$, and the zero vector otherwise. 
Let $a^{(t)}$ be the sum of this list. Binary addition is done by a Boolean circuit, so the bits of $a^{(t)}$ are obtained at scale $g_t$ (Lemma~\ref{lem:held}(\ref{it:held-boolean})). The vector $a^{(t)}$ is the sum of the vectors of the records selected for layer $t$; it takes the role that the sum $y$ of the generators has in the idealized procedure. For the layers $t$ with $\dim V_t=r$ the vectors $a^{(t)}$ can differ from each other, and so can the scales $g_t$ at which they are encoded. Let
\[
    A_r=\sum_{t:\,\dim V_t=r}g_ta^{(t)} .
\]
This is a real vector, and if $G_r>0$, then $A_r/G_r$ is the average of these vectors $a^{(t)}$ with the weights $g_t/G_r$.

The circuit computes $A_r$ as follows. Let $B\in\{0,g_t\}$ be a wire that encodes a bit of the vector $a^{(t)}$. Since $B_{tr}=g_t$ if $\dim V_t=r$ and zero otherwise, the wire $\min\{B,B_{tr}\}$ equals $B$ if $\dim V_t=r$ and is zero otherwise. So these wires encode at scale $g_t$ the vector $a^{(t)}$ if $\dim V_t=r$, and the zero vector otherwise. Each of these wires is $g_t$ times a bit of the encoded vector, and by Lemma~\ref{lem:held}(\ref{it:held-mult}) the circuit computes from them the real vector that is $g_ta^{(t)}$ if $\dim V_t=r$ and zero otherwise. The vector $A_r$ is the sum of these real vectors over all layers $t$.

Let $N_1=4dH\kappa+1$. Let $2^\mu$ bound the infinity norm of the vectors of the $n$ records, and let $\Lambda$ be the least power of two with $\Lambda\ge\max\{1,n2^\mu\}$; then $\Lambda\le2n2^\mu+1$. Every vector $a^{(t)}$ is a sum of vectors of at most $n$ records, so $\norm{a^{(t)}}\le n2^\mu\le\Lambda$ and therefore
\[
    \norm{A_r}\le\sum_{t:\,\dim V_t=r}g_t\norm{a^{(t)}}\le\Lambda G_r .
\]
So we can apply Lemma~\ref{lem:grids} to $u=A_r$ and $g=G_r$, with this $\Lambda$ and with $N=N_1$. For each shift $j=0,\dots,d$ we obtain a scale $g_{rj}\in[0,G_r]$ and an integer vector $a_{rj}$ encoded at scale $g_{rj}$. The matrix $J_{W_r}$ is encoded at scale $G_r\ge g_{rj}$, so the minimum of each of its wires with $g_{rj}$ encodes it at scale $g_{rj}$. Let
\[
    y_{rj}=J_{W_r}a_{rj}.
\]
Both factors are encoded at scale $g_{rj}$, so the circuit computes the integer vector $y_{rj}$, encoded at scale $g_{rj}$, by a Boolean computation (Lemma~\ref{lem:held}(\ref{it:held-boolean})).

Property~(\ref{it:shares-y}) makes three claims. The first, that $g_{rj}=G_r$ for at least one $j$, holds by Lemma~\ref{lem:grids}, because the scales $g_{rj}$ were obtained by applying this lemma with $g=G_r$.

For the second claim let $g_{rj}>0$. Then $G_r\ge g_{rj}>0$, so by property~(\ref{it:shares-W}) $J_{W_r}$ is the matrix of Lemma~\ref{lem:integer-projection} for $W_r$. Since $J_{W_r}\R^d=W_r$, the vector $y_{rj}=J_{W_r}a_{rj}$ lies in $W_r$.

For the third claim let $g_{rj}>0$, and assume \tagref{I1} and $1+\norm{J_{W_r}}\le\kappa$. By the second claim, $y_{rj}$ is an integer vector in $W_r$. We show that $\sgn(v^\T y_{rj})=\sgn(v^\T c)$ for every $v\in\cD\setminus W_r^\perp$, which means that $y_{rj}$ represents $c$ on $W_r$ (Definition~\ref{def:represents}). Let $v\in\cD\setminus W_r^\perp$. Since $W_r$ is spanned by vectors compatible with $c$ by \tagref{I1}, we have $v^\T c\ne0$ by Lemma~\ref{lem:represents}(\ref{it:rep-nonzero}). We assume $v^\T c>0$ and show $v^\T y_{rj}>0$; the case $v^\T c<0$ follows by replacing $v$ with $-v$. 
Let $t$ be a layer with $\dim V_t=r$. The vector $a^{(t)}$ is the sum of the vectors of the records selected for layer $t$, and these vectors span $V_t=W_r$. By \tagref{I1} each of them is compatible with $c$, so its product with $v$ is nonnegative, because $v^\T c>0$. Since $v\notin W_r^\perp$, at least one of these products is not zero, and then it is at least $1$, because $v$ and the vectors of the records are integer vectors. Hence $v^\T a^{(t)}\ge1$. Therefore $v^\T A_r/G_r\ge1$, because $A_r/G_r$ is the average of these $a^{(t)}$ with weights $g_t/G_r$. The vector $A_r/G_r$ lies in $W_r$, because it is an average of vectors $a^{(t)}\in W_r$. Since $J_{W_r}x=x$ for every $x\in W_r$ and $y_{rj}=J_{W_r}a_{rj}$, we get
\[
   \frac{y_{rj}}{(d+1)N_1}-\frac{A_r}{G_r}
   =J_{W_r}\Bigl(\frac{a_{rj}}{(d+1)N_1}-\frac{A_r}{G_r}\Bigr) .
\]
The vector in the parentheses has infinity norm at most $2/N_1$ by Lemma~\ref{lem:grids}, because $g_{rj}>0$, and $\norm{J_{W_r}}\le\kappa$ by assumption. Hence
\[
   \Bigl\lVert\frac{y_{rj}}{(d+1)N_1}-\frac{A_r}{G_r}\Bigr\rVert_\infty\le\frac{2\kappa}{N_1} .
\]
Since $\lVert v\rVert_1\le dH$ and $N_1=4dH\kappa+1$,
\[
   \Bigl\lvert\frac{v^\T y_{rj}}{(d+1)N_1}-\frac{v^\T A_r}{G_r}\Bigr\rvert
   \le\lVert v\rVert_1\cdot\frac{2\kappa}{N_1}\le\frac{2dH\kappa}{N_1}<\frac12 .
\]
Together with $v^\T A_r/G_r\ge1$ this gives $v^\T y_{rj}/((d+1)N_1)>1/2$, so $v^\T y_{rj}>0$.

\emph{Size.} For property~(\ref{it:shares-size}), Lemma~\ref{lem:grids} gives $\norm{a_{rj}}\le(d+1)N_1(\Lambda+2)$, where $N_1=4dH\kappa+1$ and $\Lambda+2\le2n2^\mu+3$. Hence
\[
    \norm{y_{rj}}\le\norm{J_{W_r}}\,\norm{a_{rj}}\le\norm{J_{W_r}}\,(d+1)(4dH\kappa+1)(2n2^\mu+3) .
\]
\end{proof}

\begin{corollary}\label{cor:UinW}
For every $r$ with $G_r>0$ we have $U\subseteq W_r$.
\end{corollary}

\begin{proof}
Recall that $U$ is the span of the vectors of the active records, that is, of the records whose capacity is positive and at least $\rho=\norm q$. After the raising these records have capacity at least $(\kappa+1)\rho$. By Lemma~\ref{lem:shares}(\ref{it:shares-W}), $W_r$ is the span of the vectors of the records with raised capacity at least $\tau_r$, and $\tau_r\le(\kappa+1)\rho$. So $W_r$ contains the vector of every active record.
\end{proof}

Property~(\ref{it:shares-sum}) is the division announced at the beginning of this section. The shares add up to $q$, and since $J_{W_r}$ is encoded at scale $G_r\ge\norm{Q_r}$, the product $J_{W_r}Q_r$ can be computed by Lemma~\ref{lem:held}.

Property~(\ref{it:shares-W}) is the exact form of the statement that $W_r$ is spanned by the active generators and by some generators whose capacity is a little below $\rho$. Indeed, a record has raised capacity at least $\tau_r$ exactly when its capacity before the raising is at least $\tau_r/(\kappa+1)$, and this number is at most $\rho$ and greater than $\kappa\rho/(\kappa+1)$. The lower bound $\tau_r>\kappa\rho$ will give $W_r\subseteq U^+$ (Lemma~\ref{lem:invariants}).

Property~(\ref{it:shares-y}) provides the vectors from which the row vector $m_{W_r}$ and the vectors of the new records are computed. Since at least one of them is encoded at the full scale $G_r$, the circuit obtains $m_{W_r}$ at scale $G_r$, and one of the new records gets the largest capacity that a record of this share can have.

In the idealized procedure the vector $y$ represents $c$ on $U$ because it is the sum of the generators. We use this property when applying Lemmas~\ref{lem:read} and~\ref{lem:newdir}. The vectors $y_{rj}$ are not sums of generators: they are obtained by rounding a weighted sum of such sums. By property~(\ref{it:shares-y}) each of them still represents $c$ on $W_r$. The hypothesis $1+\norm{J_{W_r}}\le\kappa$ of this property will be established in Lemma~\ref{lem:shortspans}.

\paragraph{The new vector $w^+$.} The idealized procedure adds $J_Uq$ to $w$. The VEF circuit adds $J_{W_r}Q_r$ for every share.

\begin{lemma}\label{lem:neww}
From $c$, $w$ and the records with their raised capacities, a $\mpm$ circuit computes the vector
\begin{equation}\label{eq:update}
   w^+=w+\sum_{r:\,G_r>0}J_{W_r}Q_r ,
\end{equation}
where $G_r$, $Q_r$ and $J_{W_r}$ are as in Lemma~\ref{lem:shares}.
\end{lemma}

\begin{proof}
The entries of $J_{W_r}$ are integers encoded at scale $G_r$, and the coordinates of $Q_r$ have absolute value at most $G_r$. So every product is computed by Lemma~\ref{lem:held}(\ref{it:held-mult}), and if $G_r=0$ all wires involved are zero.
\end{proof}

\paragraph{The new number $\sigma^+$.} The idealized procedure adds $m_Uq$ to $\sigma$, where the row vector $m_U$ is obtained from $d+1$ values of $h_P$ \tagref{R3}. For every share the VEF circuit obtains a row vector $m_{W_r}$ in the same way, by the formula of \tagref{R3} with $W_r$ in place of $U$ and a vector $y_{rj}$ in place of $y$. The values of $h_P$ in this formula are computed by the Boolean circuit $C$; this is the only part of the round that uses $C$. The VEF circuit then adds $m_{W_r}Q_r$ to $\sigma$ for every share. If $P$ is not integral, the entries of $m_{W_r}$ are fractions, and the products with the coordinates of $Q_r$ are computed by Lemma~\ref{lem:rational-readout}; this is the only place where the VEF circuit needs EF-support gates.

\begin{lemma}\label{lem:newsigma}
Assume \tagref{I1} and $1+\norm{J_{W_r}}\le\kappa$ for every $r$ with $G_r>0$, and let $m_{W_r}=p^\T J_{W_r}$. A VEF circuit computes
\begin{equation}\label{eq:updatesigma}
   \sigma^+=\sigma+\sum_{r:\,G_r>0}m_{W_r}Q_r .
\end{equation}
If $\Delta=1$, it is a $\mpm$ circuit. In general, there are vectors $u_1,\dots,u_{d(d+1)}$ computed from $c$ by a $\mpm$ circuit, and a polytope $K'$ such that
\[
   \sigma^+=\sigma+\sum_{i=1}^{d(d+1)}h_{K'}(u_i) .
\]
Furthermore, $K'$ depends only on $d$ and $L$ and has a rational extended formulation of binary length polynomial in $d$ and $L$.
\end{lemma}

\begin{proof}
By Lemma~\ref{lem:shares}, the matrix $J_{W_r}$ is encoded at scale $G_r$, and for every $j$ the vector $y_{rj}$ is encoded at a scale $g_{rj}\le G_r$. So the minimum of each wire of $J_{W_r}$ with $g_{rj}$ encodes this matrix at scale $g_{rj}$. A Boolean computation at this scale computes the $d+1$ integer points $\zeta y_{rj}$ and $\zeta y_{rj}+J_{W_r}e_i$ in binary, evaluates $C$ at them, and computes the $d$ differences
\[
    h_P(\zeta y_{rj}+J_{W_r}e_i)-h_P(\zeta y_{rj}),
\]
each as a fraction in lowest terms.

Let $g_{rj}>0$. By \tagref{I1} the subspace $W_r$ is spanned by integer vectors compatible with $c$, the vector $y_{rj}$ represents $c$ on $W_r$ by Lemma~\ref{lem:shares}(\ref{it:shares-y}), and $\zeta=dH\kappa+1>dH\norm{J_{W_r}}$. So by the Reading lemma (Lemma~\ref{lem:read}) the $i$-th difference is the $i$-th entry of $m_{W_r}$. Hence for all $j$ with $g_{rj}>0$ the results encode the same row vector $m_{W_r}$. Recall that $g_{rj}\le G_r$ for all $j$. By Lemma~\ref{lem:shares}(\ref{it:shares-y}), equality holds for at least one $j$. So the maximum over $j$ of the wires that encode a bit of $m_{W_r}$ encodes this bit at scale $G_r$ (Lemma~\ref{lem:held}(\ref{it:held-merge})).

It remains to compute the products $m_{W_r}Q_r$. Recall that $\norm{Q_r}\le G_r$. If $\Delta=1$, the entries of $m_{W_r}$ are integers, and $m_{W_r}Q_r$ is computed by Lemma~\ref{lem:held}(\ref{it:held-mult}). In general the entries are fractions with denominators at most $\Delta$. Let $\ell$ be the least integer with $2^\ell>\Delta$, and let $K'=K_\ell$ be the polytope of Lemma~\ref{lem:rational-readout}. Since $\Delta\le2^{dL}$, we have $\ell\le dL+1$, so $K'$ has a rational extended formulation of binary length polynomial in $d$ and $L$. Let $a/k$ be the $i$-th entry of $m_{W_r}$ in lowest terms, and let $t$ be the $i$-th coordinate of $Q_r$. The integers $a$ and $k$ are encoded at scale $G_r$, we have $1\le k\le\Delta<2^\ell$, and $\lvert t\rvert\le G_r$. So by Lemma~\ref{lem:rational-readout}, applied with $g=G_r$, the vector $u=\Psi(G_r,t,a,k)$ is computed by a $\mpm$ circuit and satisfies $h_{K'}(u)=at/k$. If $G_r=0$, all wires involved are zero, so $u=0$ and $h_{K'}(u)=0$. There are $d$ such products for each $r=0,\dots,d$, hence $d(d+1)$ in all. Let $u_1,\dots,u_{d(d+1)}$ be their vectors. Then $\sigma^+=\sigma+\sum_ih_{K'}(u_i)$. The inputs of these circuits are wires of the round other than $\sigma$, and these are computed from $c$ by $\mpm$ circuits (Lemmas~\ref{lem:shares}, \ref{lem:neww} and~\ref{lem:newrecords}).
\end{proof}

\paragraph{The new records.} The idealized procedure appends the generator $a=\xi y+b$, where $b$ is computed from a rational approximation of $q/\rho$ \tagref{R4}. Recall that $q=c-w$ is the residual and $\rho=\norm q$. The VEF circuit computes such a vector for every share, every vector $y_{rj}$ and every shift of the grid on which $q/\rho$ is rounded, and puts each of them into a record. Recall that a record consists of an integer vector and its capacity, the scale at which the vector is encoded.

\begin{lemma}[New records]\label{lem:newrecords}
From $c$, $w$ and the records with their raised capacities, a $\mpm$ circuit computes $(d+1)^3$ new records, one for every $r$ and every pair $j,j'\in\{0,\dots,d\}$, with the following properties.
\begin{enumerate}
\item\label{it:newrec-cap} The capacity of the record for $r,j,j'$ is at most $\kappa g_{rj}$. In particular it is at most $\kappa\rho$, and it is zero if $g_{rj}=0$.
\item\label{it:newrec-vec} If the record for $r,j,j'$ has positive capacity, then its vector is $\xi y_{rj}+b$. Here $b$ is the vector returned by the algorithm of Lemma~\ref{lem:short-direction} for a rational vector $\tilde a$ with $\norm{\tilde a-q/\rho}\le\delta$ and the columns of $J_{W_r}$, which span $W_r$.
\item\label{it:newrec-full} For every $r$ with $G_r>0$, at least one of the records for $r$ has capacity $\kappa G_r$.
\end{enumerate}
\end{lemma}

\begin{proof}
Since $\norm q=\rho$, we can apply Lemma~\ref{lem:grids} to $u=q$ and $g=\rho$, with $\Lambda=1$ and $N=\lceil2/\delta\rceil$. For each shift $j'=0,\dots,d$ we obtain a scale $\rho_{j'}\in[0,\rho]$ and an integer vector encoded at scale $\rho_{j'}$, and $\rho_{j'}=\rho$ for at least one $j'$. Let $\tilde a_{j'}$ be the rational vector obtained by dividing this integer vector by $(d+1)N$. If $\rho_{j'}>0$, then by Lemma~\ref{lem:grids}
\begin{equation}\label{eq:atilde}
     \norm{\tilde a_{j'}-q/\rho}\le2/N\le\delta .
\end{equation}
For every $r$ and every pair of shifts $j,j'$ let
\[
     \eta=\min\{g_{rj},\rho_{j'}\} .
\]
The vector $y_{rj}$ is encoded at scale $g_{rj}$, the matrix $J_{W_r}$ at scale $G_r\ge g_{rj}$, and the integer vector $(d+1)N\tilde a_{j'}$ at scale $\rho_{j'}$. These scales are at least $\eta$, so the minimum of each of these wires with $\eta$ encodes the same objects at scale $\eta$. A Boolean computation at scale $\eta$ carries out three steps. It divides the integer vector $(d+1)N\tilde a_{j'}$ by $(d+1)N$, which gives $\tilde a_{j'}$. It runs the algorithm of Lemma~\ref{lem:short-direction} with the rational vector $\tilde a_{j'}$ and, as spanning list, the columns of $J_{W_r}$; let $b$ be the integer vector that the algorithm returns. Finally it computes
\[
      a=\xi y_{rj}+b .
\]
So $b$ and $a$ are integer vectors encoded at scale $\eta$. Each wire that encodes a bit of $a$ is then multiplied by the integer $\kappa$, so that $a$ is encoded at scale $\kappa \eta$ (Lemma~\ref{lem:held}(\ref{it:held-scale})). The new record for $r,j,j'$ consists of the vector $a$ and the capacity $\kappa \eta$.

For property~(\ref{it:newrec-cap}), the capacity is $\kappa \eta\le\kappa g_{rj}$, and it is zero if $g_{rj}=0$. Since $g_{rj}\le G_r$ and $G_r\le\rho$ by \eqref{eq:groups}, it is at most $\kappa\rho$.

For property~(\ref{it:newrec-vec}) let the capacity $\kappa \eta$ be positive. Then $g_{rj}>0$ and $\rho_{j'}>0$. So $\norm{\tilde a_{j'}-q/\rho}\le\delta$ by \eqref{eq:atilde}, and $G_r\ge g_{rj}>0$, so by Lemma~\ref{lem:shares}(\ref{it:shares-W}) $J_{W_r}$ is the matrix of Lemma~\ref{lem:integer-projection} for $W_r$, whose columns span $W_r$. The vector of the record is $a=\xi y_{rj}+b$, where $b$ was computed from $\tilde a_{j'}$ and these columns.

For property~(\ref{it:newrec-full}) let $G_r>0$. By Lemma~\ref{lem:shares}(\ref{it:shares-y}) some $j$ has $g_{rj}=G_r$, and by Lemma~\ref{lem:grids} some $j'$ has $\rho_{j'}=\rho$. Since $G_r\le\rho$, for this pair $\eta=G_r$, and the record has capacity $\kappa G_r$.
\end{proof}

The next round receives the records with which this round started, with their capacities as raised at its beginning, and in addition the $(d+1)^3$ new records. This completes the round.

\subsection{Correctness of the VEF circuit}\label{sec:correctness}

We now show (Lemma~\ref{lem:invariants}) that in the VEF circuit the invariants \tagref{I1}--\tagref{I3} hold before and after every round, and that every round has the properties \tagref{P1}--\tagref{P3}. By Lemma~\ref{lem:progress} the VEF circuit then outputs $h_P(c)$. The proof uses Lemma~\ref{lem:shares}(\ref{it:shares-y}) and Lemma~\ref{lem:newsigma}, which assume that $1+\norm{J_{W_r}}\le\kappa$ for every $r$ with $G_r>0$. So we first prove this bound (Lemma~\ref{lem:shortspans}).

Recall from Section~\ref{sec:parameters} that $\kappa$ is an upper bound on $1+\norm{J_V}$ for all subspaces $V$ spanned by integer vectors of infinity norm at most $2^{\beta}$. The vectors of the records can have infinity norm larger than $2^{\beta}$, so this bound does not apply to the subspaces $W_r$ directly. By Lemma~\ref{lem:newrecords} each of these vectors has the form $\xi y+b$, where $b$ is an output of Lemma~\ref{lem:short-direction}. Since $\xi>2^{\beta}$, we have $\norm{\xi y}>2^{\beta}$ unless $y=0$, but $\norm b\le2^{\beta}$. We call $b$ the \emph{short part} of the vector. The next lemma shows that the short parts span the same subspaces as the vectors themselves. %

\begin{lemma}\label{lem:shortspans}
In every round and for every $\theta>0$, the span of the vectors of the records with raised capacity at least $\theta$ equals the span of their short parts. Consequently, $1+\norm{J_{W_r}}\le\kappa$ for every $r$ with $G_r>0$.
\end{lemma}

\begin{proof}
We prove the first assertion by induction on the number of rounds. In round~$1$ the list of records is empty, so both spans are $\{0\}$.

Assume that the first assertion holds in round $k$. We prove it for round $k+1$. Let $\rho_k=\norm{c-w}$ in round $k$. We call the records with which round $k$ started \emph{old} and the records that round $k$ creates \emph{new}. Let $\theta>0$. Round $k+1$ multiplies all capacities by $\kappa+1$. So the records with raised capacity at least $(\kappa+1)\theta$ in round $k+1$ are the old records whose raised capacity in round $k$ is at least $\theta$, together with the new records with capacity at least $\theta$. Since $\theta>0$ is arbitrary, it suffices to show that the vectors of these records and their short parts span the same subspace.

By the induction hypothesis, the vectors of the old records whose raised capacity in round $k$ is at least $\theta$ and their short parts span the same subspace $V$. Consider a new record with capacity at least $\theta$, say the record for $r,j,j'$. By Lemma~\ref{lem:newrecords}, applied to round $k$, its vector is $\xi y_{rj}+b$ with short part $b$, and its capacity is at most $\kappa g_{rj}$ and at most $\kappa\rho_k$. This capacity is positive, so $g_{rj}>0$, and hence $y_{rj}\in W_r$ by Lemma~\ref{lem:shares}(\ref{it:shares-y}). Recall that $g_{rj}\le G_r$. So $G_r>0$, and by Lemma~\ref{lem:shares}(\ref{it:shares-W}) the subspace $W_r$ is spanned by the vectors of the old records whose raised capacity in round $k$ is at least $\tau_r$. Since $\tau_r>\kappa\rho_k\ge\theta$, we have $W_r\subseteq V$, and so $y_{rj}\in V$. Hence
\[
   V+\spn\{\xi y_{rj}+b\}=V+\spn\{b\} .
\]
So $V$ together with the vectors of all new records with capacity at least $\theta$ spans the same subspace as $V$ together with their short parts, which is what we had to show.

For the second assertion let $G_r>0$. By Lemma~\ref{lem:shares}(\ref{it:shares-W}), $W_r$ is the span of the vectors of the records with raised capacity at least $\tau_r>0$. By the first assertion with $\theta=\tau_r$, it is spanned by the short parts of these records, which are integer vectors of infinity norm at most $2^{\beta}$. So $1+\norm{J_{W_r}}\le\kappa$ by the choice of $\kappa$.
\end{proof}

With Lemma~\ref{lem:shortspans}, the bound $1+\norm{J_{W_r}}\le\kappa$ assumed in Lemma~\ref{lem:shares}(\ref{it:shares-y}) and Lemma~\ref{lem:newsigma} holds in every round. Their other assumption is the invariant \tagref{I1}. It is proved in the next lemma by induction on the rounds, together with the other invariants and the properties \tagref{P1}--\tagref{P3}. The lemma also shows that the norm of the residual $q=c-w$ grows by a factor of at most $\kappa$ in a round. Recall that this is why every round begins by multiplying all capacities by $\kappa+1$: a record that is active before the round is then active after it.

\begin{lemma}\label{lem:invariants}
In the VEF circuit, \tagref{I1}--\tagref{I3} hold before and after every round, and every round has properties \tagref{P1}--\tagref{P3}. Moreover $\rho^+\le\kappa\rho$ in every round, where $\rho=\norm q$ and $\rho^+=\norm{q^+}$ are the norms of the residual before and after the round.
\end{lemma}

\begin{proof}
Before the first round $w=0$, $\sigma=0$ and there are no records, so the invariants hold. Consider a round, and assume that the invariants hold before it. We show that they hold after it, that the round has the properties \tagref{P1}--\tagref{P3}, and that $\rho^+\le\kappa\rho$. Since the state after a round is the state before the next one, the lemma then follows by induction on the rounds.

Let $\rho=0$. Then all $G_r$ are zero by \eqref{eq:groups}, so the sums in \eqref{eq:update} and \eqref{eq:updatesigma} are empty, and $w^+=w$ and $\sigma^+=\sigma$. By Lemma~\ref{lem:newrecords}(\ref{it:newrec-cap}) every new record has capacity at most $\kappa\rho=0$, so the round adds no record with positive capacity. Hence \tagref{I1} holds after the round, since the generators are the vectors of the records with positive capacity. Also $\rho^+=0$, so \tagref{I2} holds after the round, and \tagref{I3} holds because $w^+=w$ and $\sigma^+=\sigma$. In the case $\rho=0$, property \tagref{P1} requires only $w^+=w$ and $\sigma^+=\sigma$, and properties \tagref{P2} and \tagref{P3} hold vacuously.

Assume now that $\rho>0$. By Lemma~\ref{lem:shortspans}, $1+\norm{J_{W_r}}\le\kappa$ for every $r$ with $G_r>0$.

\emph{The residual.} By \eqref{eq:update}, $q^+=q-\sum_{r:\,G_r>0}J_{W_r}Q_r$. By \eqref{eq:groups}, $q=\sum_rQ_r$, and $Q_r=0$ if $G_r=0$. So $q^+=\sum_{r:\,G_r>0}(I-J_{W_r})Q_r$. Since $\norm{Q_r}\le G_r$ and $\sum_rG_r=\rho$, this gives
\begin{equation}\label{eq:errorgrowth}
   \rho^+\le\sum_{r:\,G_r>0}\bigl(1+\norm{J_{W_r}}\bigr)G_r\le\kappa\sum_rG_r=\kappa\rho .
\end{equation}

\emph{Invariant \tagref{I1}.} The old records keep their vectors. Consider a new record with positive capacity, say the record for $r,j,j'$. By Lemma~\ref{lem:newrecords}(\ref{it:newrec-cap}) its capacity is at most $\kappa g_{rj}$, so $g_{rj}>0$, and hence $G_r>0$, because $g_{rj}\le G_r$ (Lemma~\ref{lem:shares}). By Lemma~\ref{lem:newrecords}(\ref{it:newrec-vec}) the vector of the record is $a=\xi y_{rj}+b$, where $b$ is the vector returned by the algorithm of Lemma~\ref{lem:short-direction} for a rational vector $\tilde a$ with $\norm{\tilde a-q/\rho}\le\delta$ and a spanning list of $W_r$. The subspace $W_r$ is spanned by vectors of records with positive capacity (Lemma~\ref{lem:shares}(\ref{it:shares-W})), that is, by generators, and these are compatible with $c$ by \tagref{I1}. The vector $y_{rj}$ represents $c$ on $W_r$ by Lemma~\ref{lem:shares}(\ref{it:shares-y}). Finally, $w\in U$ by \tagref{I2}, $U\subseteq W_r$ by Corollary~\ref{cor:UinW}, and $w\ne c$ because $\rho>0$. So the hypotheses of Lemma~\ref{lem:newdir} hold for $a$ and $V=W_r$, and $a$ is compatible with $c$ by Lemma~\ref{lem:newdir}(\ref{it:newdir-compat}).

\emph{Invariant \tagref{I2} and property \tagref{P1}.} Both concern only the case $\rho^+>0$, so let $\rho^+>0$. After the round, the capacity of every old record is its raised capacity. By definition, $U$ is the span of the vectors of the records that are active before the round, and $U^+$ is the span of the vectors of the records that are active after it, that is, whose capacity is then at least $\rho^+$. Since $\rho^+\le\kappa\rho$ by \eqref{eq:errorgrowth}, every record with raised capacity greater than $\kappa\rho$ is active after the round, and its vector belongs to $U^+$. This applies to the records that are active before the round: their capacity is at least $\rho$, so their raised capacity is at least $(\kappa+1)\rho$. It also applies, for every $r$ with $G_r>0$, to the records whose vectors span $W_r$: their raised capacity is at least $\tau_r>\kappa\rho$ by Lemma~\ref{lem:shares}(\ref{it:shares-W}). Therefore
\begin{equation}\label{eq:WinU}
   U\subseteq U^+\qquad\text{and}\qquad W_r\subseteq U^+\quad\text{for every $r$ with }G_r>0 .
\end{equation}
The first inclusion is \tagref{P1}. For \tagref{I2}, we have $w^+=w+\sum_{r:\,G_r>0}J_{W_r}Q_r$ by \eqref{eq:update}. Here $w\in U$ by \tagref{I2}, and $J_{W_r}Q_r\in W_r$ because $J_{W_r}\R^d=W_r$ (Lemma~\ref{lem:integer-projection}). So $w^+\in U^+$ by \eqref{eq:WinU}.

\emph{Invariant \tagref{I3}.} By Lemma~\ref{lem:newsigma}, \eqref{eq:updatesigma} holds with $m_{W_r}=p^\T J_{W_r}$. Together with \eqref{eq:update} we get
\[
   \sigma^+-\sigma=\sum_{r:\,G_r>0}p^\T J_{W_r}Q_r=p^\T(w^+-w) .
\]
Since $\sigma=p^\T w$ before the round, $\sigma^+=p^\T w^+$.

\emph{Properties \tagref{P2} and \tagref{P3}.} Let $\rho^+>0$ and $U^+=U$. For every $r$ with $G_r>0$ we have $U\subseteq W_r$ by Corollary~\ref{cor:UinW} and $W_r\subseteq U^+=U$ by \eqref{eq:WinU}, so $W_r=U$. Since $W_r$ has dimension $r$ (Lemma~\ref{lem:shares}(\ref{it:shares-W})), at most one $r$ has $G_r>0$. Since $\sum_rG_r=\rho>0$ by \eqref{eq:groups}, exactly one $r$ has $G_r>0$. For this $r$, \eqref{eq:groups} gives $G_r=\rho$ and $Q_r=q$. Moreover $J_{W_r}=J_U$, because the matrix of Lemma~\ref{lem:integer-projection} depends only on the subspace. Hence $w^+=w+J_Uq$ by \eqref{eq:update}, and so $q^+=c-w^+=q-J_Uq$. Since $1+\norm{J_U}\le\kappa$, Lemma~\ref{lem:far}, applied with $V=U$ and $x=q$, gives $\dist_\infty(q^+,U)\ge\varepsilon\norm{q^+}=\varepsilon\rho^+$. As $U^+=U$, this is \tagref{P2}.

For property \tagref{P3} let $\rho^+>0$ and $\dist_\infty(q,U)\ge\varepsilon\rho$. By \tagref{P1} we have $U\subseteq U^+$. Suppose that $U^+=U$. Then, as shown for \tagref{P2}, exactly one $r$ has $G_r>0$, and for this $r$ we have $W_r=U$ and $G_r=\rho$. By Lemma~\ref{lem:newrecords}(\ref{it:newrec-full}) there is a new record for $r$ with capacity $\kappa G_r=\kappa\rho$. This capacity is positive and at least $\rho^+$ by \eqref{eq:errorgrowth}, so the record is active after the round, and its vector $a$ belongs to $U^+=U$. On the other hand, the hypotheses of Lemma~\ref{lem:newdir} hold for $a$ and $V=W_r=U$; this was checked in the step for \tagref{I1} for every new record with positive capacity. Since $\dist_\infty(q,U)\ge\varepsilon\rho$, Lemma~\ref{lem:newdir}(\ref{it:newdir-notin}) gives $a\notin U$. This is a contradiction. Hence $U\subsetneq U^+$.
\end{proof}

Therefore, by Lemmas~\ref{lem:invariants} and~\ref{lem:progress}, the residual $q=c-w$ vanishes after the last round and the VEF circuit correctly outputs $h_P(c)$.

\subsection{Size}\label{sec:size}

It remains to bound the bit lengths of the integers that occur in the VEF circuit, and its size.

\emph{Vectors of the records.} Suppose that before a round there are $n$ records and that their vectors have infinity norm at most $2^\mu$. By Lemma~\ref{lem:shares}(\ref{it:shares-size}),
\[
   \norm{y_{rj}}\le\norm{J_{W_r}}\,(d+1)(4dH\kappa+1)(2n2^\mu+3) .
\]
Since $\norm{J_{W_r}}\le\kappa$ by Lemma~\ref{lem:shortspans}, we get $\norm{y_{rj}}\le\kappa(d+1)(4dH\kappa+1)(2n2^\mu+3)$. A new vector has the form $\xi y_{rj}+b$ with $\norm b\le2^{\beta}$ (Lemma~\ref{lem:newrecords}), so
\[
   \norm{\xi y_{rj}+b}\le \xi\kappa(d+1)(4dH\kappa+1)(2n2^\mu+3)+2^{\beta} .
\] Here $\xi$, $\kappa$, $H$ and $2^{\beta}$ are the parameters of Section~\ref{sec:parameters}, whose bit length is polynomial in $d$ and $L$, and $n\le(2d+2)(d+1)^3$. So there is a number $\lambda$, polynomial in $d$ and $L$ and the same for every round, such that the vectors of the new records have infinity norm at most $2^{\mu+\lambda}$. Since there are no records before the first round, after $k$ rounds all vectors of records have infinity norm at most $2^{k\lambda}$, and their bit length is polynomial in $d$ and $L$.

\emph{Queries.} Theorem~\ref{th:bounded} requires the Boolean circuit $C$ to be correct on integer vectors whose entries have at most $\mathsf q(d,L)$ bits, and we can now define the polynomial $\mathsf q$. The VEF circuit evaluates $C$ only at the points $\zeta y_{rj}$ and $\zeta y_{rj}+J_{W_r}e_i$. These points have infinity norm at most $\zeta\norm{y_{rj}}+\kappa$, and by the bound on $\norm{y_{rj}}$ above, the bit length of this number is at most a polynomial in $d$ and $L$. We let $\mathsf q$ be this polynomial.

The answers of $C$ are processed by Boolean computations, which work with a fixed number of bits, so we also need a bound on the size of the answers. The value $h_P(z)$ equals $v^\T z$ for a vertex $v$ of $P$. Since $\norm v\le2^L$, we get $\lvert h_P(z)\rvert\le\sum_i\lvert v_i\rvert\,\lvert z_i\rvert\le d\,2^L\norm z$. Since $z$ and $D_vv$ are integer vectors and $1\le D_v\le\Delta$, the number $D_vh_P(z)$ is an integer, so $h_P(z)$ is a fraction with denominator at most $\Delta$. So the answers, and the entries of $m_{W_r}$, have polynomially many bits.

\emph{Gates.} A round creates $(d+1)^3$ new records (Lemma~\ref{lem:newrecords}), so there are at most $(2d+2)(d+1)^3$ records at any time. A round consists of the circuits of Lemmas~\ref{lem:shares}, \ref{lem:neww}, \ref{lem:newsigma} and~\ref{lem:newrecords}. These use a sorting network for the capacities and the cutting of the residual $q$ into parts (proof of Lemma~\ref{lem:shares}), the rounding circuits of Lemma~\ref{lem:grids} (in Lemmas~\ref{lem:shares} and~\ref{lem:newrecords}), the operations of Lemma~\ref{lem:held}, and Boolean computations. Each is used polynomially often, because the numbers of records, of shares and of shifts are polynomial in $d$. The Boolean computations are the lattice algorithm of Lemma~\ref{lem:integer-projection} for the matrices $J_{W_r}$ (Lemma~\ref{lem:shares}), the lattice algorithm of Lemma~\ref{lem:short-direction} for the vectors $b$ (Lemma~\ref{lem:newrecords}), evaluations of the given circuit $C$ (Lemma~\ref{lem:newsigma}), and arithmetic on integers of polynomial length. By Lemma~\ref{lem:held}(\ref{it:held-boolean}) a Boolean circuit with $m$ gates is carried out with $O(m)$ gates of the VEF circuit. So the size of the VEF circuit is polynomial in $d$, $L$ and the size of $C$. All these parts are given explicitly, and the Boolean circuits for the lattice algorithms can be constructed in polynomial time (Section~\ref{sec:circuits}); so the VEF circuit can be constructed from $C$ and $L$ in polynomial time.

\emph{The EF-support gate.} The circuits of Lemmas~\ref{lem:shares}, \ref{lem:neww} and~\ref{lem:newrecords} are $\mpm$ circuits, so EF-support gates occur only in the computation of $\sigma^+$ (Lemma~\ref{lem:newsigma}). If $\Delta=1$, this computation is also done by a $\mpm$ circuit, so the VEF circuit is a $\mpm$ circuit, which proves Theorem~\ref{th:bounded}(\ref{it:bounded-integral}). Otherwise, by Lemma~\ref{lem:newsigma}, in each round $\sigma^+-\sigma$ is the sum of $d(d+1)$ values $h_{K'}(u_i)$, where the vectors $u_i$ are computed from $c$ by a $\mpm$ circuit, and $K'$ has a rational extended formulation of binary length polynomial in $d$ and $L$. Over the $2d+2$ rounds there are $d(d+1)(2d+2)$ such values. The number $\sigma$ is not used to compute $w$, the capacities or any of the vectors $u_i$. Hence the VEF circuit can first compute all the vectors $u_i$ by a $\mpm$ circuit $\Phi$, and then evaluate one EF-support gate for the product polytope $K$ of Remark~\ref{rem:product}, whose factors are these polytopes $K'$. So $\xc(K)$ is polynomial in $d$ and $L$. This proves Theorem~\ref{th:bounded}(\ref{it:bounded-general}) and completes the proof of the theorem.

\section{From circuits to virtual extended formulations}\label{sec:vef}

Hertrich and Loho~\cite[Theorem~4.1]{HertrichLoho} show that a maxout network for $h_P$ of size $s$ gives $\vxc(P)\le4s$. For $\mpm$ circuits this already yields the virtual extension bound in the integral case. We need the statement for VEF circuits, with control of the binary length; this is Theorem~\ref{th:circuit-to-vef} at the end of this section. We follow the structure of the proof of Hertrich and Loho: a monotone circuit computes the support function of a polytope with a small extended formulation (Proposition~\ref{prop:monotone-ef}), and every circuit computes the difference of two functions computed by monotone circuits (Proposition~\ref{prop:difference}).

\begin{definition}
A \emph{support circuit} is a directed acyclic graph with $d$ \emph{input nodes}
$x_1,\dots,x_d$, which have no incoming edges, and a designated \emph{output node}.
Every other node $v$ is a \emph{gate}; it has an ordered list of $k_v$ nodes 
(not necessarily distinct) from
which an edge leads to $v$, called its \emph{children}, and a polytope
$K_v\subseteq\R^{k_v}$ given by a rational extended formulation.
On an input $c\in\R^d$, the value of $x_i$ is $c_i$, and the value of a gate $v$ is
$h_{K_v}(z)$, where $z\in\R^{k_v}$ is the vector of values of its children.
The circuit computes the function $f\colon\R^d\to\R$ that maps $c$ to the value of
the output node. Its size is the number of its gates plus the total binary length of their formulations. The circuit is \emph{monotone} if $K_v\subseteq\R^{k_v}_{\ge0}$
for every gate $v$.
\end{definition}

\begin{observation}\label{obs:vef-support}
A VEF circuit of size $s$ is a support circuit of size $O(s)$.
\end{observation}

\begin{proof}
As noted in Section~\ref{sec:circuits}, maximum, addition and subtraction are support functions of small polytopes as well. So every gate of a VEF circuit can be taken to be an EF-support gate. A maximum, addition or subtraction gate then has a formulation of constant binary length, so the size grows by at most a constant factor.
\end{proof}

\begin{proposition}\label{prop:monotone-ef}
Let a monotone support circuit of size $s$ compute $f\colon\R^d\to\R$. Given the
circuit, one can construct, in time polynomial in $s$, a rational extended formulation of a nonempty polytope $R\subseteq\R^d$ with $f=h_R$.
\end{proposition}

\begin{proof}
We may restrict the circuit to the nodes from which the output node $\varrho$ can be reached. If $\varrho$ is an input $c_i$, take $R=\{e_i\}$; so assume that $\varrho$ is a gate. Let the formulation of $K_v$ be
\[
   K_v=\{L_vy+t_v:\ F_vy\le f_v,\ G_vy=g_v\}.
\]
If every $K_v$ were a single point $\alpha_v$, the circuit would compute a linear function $\sum_i\lambda_{c_i}c_i$. Its coefficients are weights on the nodes, determined from the output node towards the inputs: the output node has weight $1$, and every other node $u$ has weight
\[
   \lambda_u=\sum\{\alpha_{v,k}\lambda_v:\ \text{the $k$-th child of $v$ is $u$}\}.
\]
In general, the value of a gate is the largest value over the choices of $\alpha_v\in K_v$. Since all these points are nonnegative, the value of the output node is the largest value of $\sum_i\lambda_{c_i}c_i$ over all such choices, and $R$ will be the set of the resulting weight vectors $(\lambda_{c_1},\dots,\lambda_{c_d})$.

We describe $R$ by an explicit extended formulation. Its variables are the weights: $\lambda_v$ for each node, and $x_{v,k}=\lambda_v\alpha_{v,k}$, the contribution of gate $v$ to the weight of its $k$-th child; we write $x_v=(x_{v,k})_{k\le k_v}$. The condition $\alpha_v\in K_v$ becomes $x_v\in\lambda_vK_v$, which is expressed by the formulation of $K_v$ scaled by $\lambda_v$, with a vector of variables $y_v$ for each gate. This scaling is the one used by Balas~\cite{Balas} to formulate the convex hull of a union of polytopes. The constraints are
\begin{equation}\label{eq:system}
\begin{aligned}
   &\lambda_\varrho=1,\qquad
     \lambda_u=\sum\{x_{v,k}:\ \text{the $k$-th child of $v$ is $u$}\}\quad(u\ne\varrho),\\
   &F_vy_v\le\lambda_vf_v,\qquad G_vy_v=\lambda_vg_v,\qquad
     x_v=L_vy_v+\lambda_vt_v\quad(v\text{ a gate}),
\end{aligned}
\end{equation}
and their solutions are mapped to the point $(\lambda_{c_1},\dots,\lambda_{c_d})\in\R^d$, with $\lambda_{c_i}=0$ if the input $c_i$ is not reachable. Let $R$ be the image. It remains to show that $R$ is a nonempty polytope, that $h_R=f$, and that \eqref{eq:system} has binary length polynomial in $s$.

We show that the solution set of \eqref{eq:system} is bounded. For $\lambda_v\ge0$, the constraints containing $y_v$ imply $x_v\in\lambda_v K_v$. When $\lambda_v=0$, boundedness of the formulation of $K_v$ implies $y_v=0$ and $x_v=0$. Since $\lambda_\varrho=1$ and every $K_v$ is nonnegative and bounded, induction in topological order from the output node shows that all variables $\lambda$ and $x$ are nonnegative and that all variables are bounded. So $R$ is a polytope.

Fix $c\in\R^d$. The value $\operatorname{val}(u)$ of a node $u$ is $c_i$ if $u$ is the input $c_i$, and
\[
   \operatorname{val}(v)=h_{K_v}\bigl(\operatorname{val}(u_{v,1}),\dots,\operatorname{val}(u_{v,k_v})\bigr)
\]
if $v$ is a gate with children $u_{v,1},\dots,u_{v,k_v}$. So $\operatorname{val}(\varrho)=f(c)$. For a solution of \eqref{eq:system} and a gate $v$, the definition of the support function gives
\begin{equation}\label{eq:local}
    \lambda_v\operatorname{val}(v)\ \ge\ \sum_{k\le k_v}x_{v,k}\operatorname{val}(u_{v,k}).
\end{equation}
Add these inequalities over all gates. On the right, the terms with a given child $u$ add up to $\lambda_u\operatorname{val}(u)$. The contributions of all gates other than $\varrho$ cancel, and there remains
\[
    \operatorname{val}(\varrho)\ \ge\ \sum_{i}\lambda_{c_i}c_i ,
\]
which is the value of $c$ at the image point. Hence $h_R(c)\le\operatorname{val}(\varrho)=f(c)$. For the converse, choose for every gate a point of $K_v$ that attains $h_{K_v}$ at the values of its children, and determine $\lambda$ and $x$ in topological order from the output node by letting $x_v$ be $\lambda_v$ times this point. Then all inequalities \eqref{eq:local} hold with equality, and so does their sum. Thus $h_R(c)=\operatorname{val}(\varrho)$, so $h_R=f$; in particular, \eqref{eq:system} is feasible, so $R$ is nonempty.

Each gate contributes one block of constraints to \eqref{eq:system}, regardless of how often the gate is used, so the binary length of \eqref{eq:system} is polynomial in the size of the circuit.
\end{proof}

\begin{proposition}\label{prop:difference}
Let a support circuit of size $s$ compute $f\colon\R^d\to\R$. Given the circuit, one can construct, in time polynomial in $s$, two monotone support circuits of size polynomial in $s$ that compute functions $g$ and $h$ with $f=g-h$.
\end{proposition}

\begin{proof}
We replace every node $x$ of the given circuit by two nodes $x^+,x^-$ of a monotone support circuit, with values satisfying $x=x^+-x^-$. For the output node $\varrho$, the nodes $\varrho^+$ and $\varrho^-$ then compute $g$ and $h$.

We construct the new nodes in topological order. For an input $c_i$, take $c_i^+=c_i$, and let $c_i^-$ be a node of value zero, namely a gate with the child $c_i$ and $K=\{0\}$.

Now let $x=h_A(z)$ be a gate, where $z$ is the vector of values of its children. The nodes representing the children are already constructed; let $z^+$ and $z^-$ be the vectors of their values, so that $z=z^+-z^-$. To shift $A$ into the nonnegative orthant, choose integer vectors $l\le0\le u$ with $l\le\alpha\le u$ coordinatewise for all $\alpha\in A$. For every $\alpha\in A$,
\[
   \alpha^\T(z^+-z^-)=(\alpha-l)^\T z^++(u-\alpha)^\T z^--\bigl(-l^\T z^++u^\T z^-\bigr),
\]
and the last term does not depend on $\alpha$. Taking the maximum over $\alpha\in A$ gives $x=x^+-x^-$ for
\[
    x^+=h_{A'}(z^+,z^-),\quad A'=\{(\alpha-l,\;u-\alpha):\alpha\in A\},
    \qquad
    x^-=h_{\{(-l,\;u)\}}(z^+,z^-).
\]
By the choice of $l$ and $u$, both polytopes lie in the nonnegative orthant.

A formulation of $A'$ is obtained from that of $A$ by changing the affine map. The polytope $A$ is the image under an affine map of a polytope given by a rational system, whose vertices have encoding length polynomial in that of the system~\cite[Theorem~10.2]{Schrijver}. So $l$ and $u$ can be chosen with polynomial bit length. Every node of the given circuit gives at most two new nodes, so the size increases only polynomially.
\end{proof}

\begin{theorem}\label{th:circuit-to-vef}
Let a VEF circuit of size $s$ compute $f\colon\R^d\to\R$. Given the circuit, one can construct, in time polynomial in $s$, rational extended formulations of nonempty polytopes $Q,R\subseteq\R^d$ such that
\[
     f(c)=h_R(c)-h_Q(c)\qquad\text{for all }c\in\R^d .
\]
If $f=h_P$ for a polytope $P$, then $P+Q=R$.
\end{theorem}

\begin{proof}
By Observation~\ref{obs:vef-support}, the VEF circuit is a support circuit of size $O(s)$. By Proposition~\ref{prop:difference} we obtain monotone support circuits for functions $g$ and $h$ with $f=g-h$. Applying Proposition~\ref{prop:monotone-ef} to these circuits, we obtain polytopes $R$ and $Q$ with $g=h_R$ and $h=h_Q$. If $f=h_P$, then $h_P+h_Q=h_R$.
Since $h_P+h_Q=h_{P+Q}$ and a compact convex set is determined by its support function, this gives $P+Q=R$.
\end{proof}

Theorem~\ref{th:rational}(\ref{it:rational-vef}) follows from Theorem~\ref{th:rational}(\ref{it:rational-circuit}) and Theorem~\ref{th:circuit-to-vef}.

\section{Consequences}\label{sec:consequences}

\subsection{Assignment and matching}

\begin{proof}[Proof of Corollary~\ref{cor:matching}]
The tropical permanent is the support function of the Birkhoff polytope, whose vertices are the permutation matrices. On integer matrices it is computed in polynomial time by the Hungarian method~\cite{Kuhn}, and Theorem~\ref{th:integral} applies.

Let $G$ be a graph with $n$ vertices. Its matching polytope and its perfect matching polytope are $0/1$ polytopes in $\R^E$, and for integer weights of polynomial bit length their support functions are computed in polynomial time by Edmonds' algorithm~\cite{Edmonds}. With $G$ fixed, these algorithms are Boolean circuits of size polynomial in $n$ and the bit length of the weights. Theorem~\ref{th:bounded} with $L=1$ gives the circuits. The bounds on $\nnc$ and $\vxc$ follow from the fact that a $\mpm$ circuit of size $s$ is a maxout network of size at most $s$ and from $\vxc(P)\le4\nnc(P)$~\cite[Theorem~4.1]{HertrichLoho}.
\end{proof}

\subsection{Binary polytopes with small extensions}

\begin{proof}[Proof of Corollary~\ref{cor:xc}]
Let $k=\mathsf q(d,1)$ be the number of bits required by Theorem~\ref{th:bounded} for $L=1$, and let $\epsilon=2^{-k-3}/(d+1)$. By the rounding theorem of Rothvo{\ss}~\cite[Theorem~6]{RothvossBinary} there is a polytope $P'$ with
\[
     P\subseteq P'\subseteq P+\epsilon B_2 ,
\]
where $B_2$ is the Euclidean unit ball, that has a rational extended formulation with $O(\xc(P)+d)$ inequalities and binary length polynomial in $d$, $\xc(P)$ and $\log(1/\epsilon)$. For every integer vector $z$ with $\norm z\le2^k$, in particular for every $z$ with entries of at most $k$ bits,
\[
   h_P(z)\le h_{P'}(z)\le h_P(z)+\epsilon\lVert z\rVert_2<h_P(z)+1 .
\]
We compute $h_{P'}(z)$ by solving the rational linear program over the extended formulation of $P'$. Let $x^*\in P'$ be the projection of the optimal solution returned by an exact polynomial-time LP algorithm~\cite{Khachiyan}. We evaluate $z^\T x^*$ by rational arithmetic, obtaining a fraction $u/v$ with $v>0$.
To compute $\lfloor u/v\rfloor$, we find the largest integer $m$ satisfying $mv\le u$. Since $v\ge1$, we can find $m$ by binary search between $-\lvert u\rvert$ and $\lvert u\rvert$, using only integer arithmetic. The preceding inequality gives $m=h_P(z)$, since $h_P(z)$ is an integer.
The computation takes polynomial time, so with the formulation of $P'$ fixed it gives a Boolean circuit of size polynomial in $d$ and $\xc(P)$. Theorem~\ref{th:bounded} applies.
\end{proof}

The corollary is nonuniform because the theorem of Rothvo{\ss} asserts the existence of the rounded formulation without providing it.

\subsection{Equivalence of exact optimization, VEF circuits, and virtual extended formulations}\label{sec:converse}

\begin{proof}[Proof of Corollary~\ref{cor:equiv}]
For rational polytopes, we prove the cycle $(\ref{it:eq-alg})\Rightarrow(\ref{it:eq-vefc})\Rightarrow(\ref{it:eq-vef})\Rightarrow(\ref{it:eq-alg})$. Given a polynomial-time algorithm for exact optimization, Theorem~\ref{th:rational}(\ref{it:rational-circuit}) constructs a VEF circuit for $h_{P_n}$ in polynomial time. From this circuit, Theorem~\ref{th:circuit-to-vef} constructs rational extended formulations of two polytopes $Q_n$ and $R_n$ satisfying $P_n+Q_n=R_n$, again in polynomial time. To recover an optimization algorithm from these formulations, observe that
\[
  h_{P_n}(z)=h_{R_n}(z)-h_{Q_n}(z).
\]
We construct the two formulations, solve their linear programs with objective $z$, and subtract the optimal values. This takes time polynomial in $n$ and the encoding length of $z$.

For integral polytopes, Theorem~\ref{th:integral} constructs a $\mpm$ circuit directly from the optimization algorithm, giving $(\ref{it:eq-alg})\Rightarrow(\ref{it:eq-mpm})$ without a supplied bound on the vertex coordinates. Every $\mpm$ circuit is a VEF circuit, so $(\ref{it:eq-mpm})\Rightarrow(\ref{it:eq-vefc})$. The steps $(\ref{it:eq-vefc})\Rightarrow(\ref{it:eq-vef})\Rightarrow(\ref{it:eq-alg})$ above also apply without a vertex bound. This closes the cycle through all four statements.
\end{proof}

\begin{remark}[Circuit size for integral polytopes]
Corollary~\ref{cor:equiv} requires the circuits for $P_n$ to be constructible in polynomial time. If we ask only whether small circuits exist, we can still relate exact optimization on integer objectives to the computation of the support function on real objectives. Let $P\subseteq\R^d$ be integral, with vertex coordinates of at most $L$ bits, where $L$ is polynomial in $d$. Suppose first that a $\mpm$ circuit of size $s$ computes $h_P$ on all real objectives. On an integer input, each gate increases the maximum bit length of its arguments by at most one. Evaluating the gates on $k$-bit inputs therefore gives a Boolean circuit of size polynomial in $s$ and $k$. Conversely, by Theorem~\ref{th:bounded}, a polynomial-size Boolean circuit for $h_P$ on integer objectives with $\mathsf q(d,L)$ bits per coordinate gives a polynomial-size $\mpm$ circuit for $h_P$ on all real objectives.
\end{remark}

\begin{remark}[Common denominators]\label{rem:common-denominators}
For rational polytopes with a common denominator, the EF-support gate of Theorem~\ref{th:rational} can be replaced by a multiplication by a fixed constant. Suppose the vertex coordinates of $P$ have a common denominator $\Lambda$ of polynomial bit length. Then $\Lambda P$ is integral. On integer objectives its support function is $h_{\Lambda P}(z)=\Lambda h_P(z)$, so a Boolean circuit for $h_P$ also gives one for $h_{\Lambda P}$. Theorem~\ref{th:bounded} now gives a $\mpm$ circuit for $h_{\Lambda P}$, and multiplying its output by the fixed constant $1/\Lambda$ gives $h_P$. A polynomial bit bound on each individual denominator need not give a polynomial bit bound on their common denominator.
\end{remark}

\section{Open problems}\label{sec:open}

The polynomials in our bounds are large, since the circuit simulates lattice algorithms, among them the basis reduction~\cite{LLL} used by the algorithm of Frank and Tardos, and many copies of the optimization algorithm. It would be interesting to find direct constructions of small $\mpm$ circuits for the tropical permanent or for matching.

Black et al.~\cite[Proposition~11.1]{BlackEtAlSuffice} construct rational polytopes with polynomial-size inequality descriptions and vertex coordinates of polynomial bit length for which every rational-weight ReLU network computing the support function exactly requires exponentially many bits to encode its parameters. This does not bound the number of gates when arbitrary real constants are allowed. Is there a family of rational polytopes with vertices of polynomial encoding length and a polynomial-time optimization algorithm whose support functions have no circuits of polynomial size with maximum, addition, subtraction and multiplication by real constants? By Theorem~\ref{th:rational} such a family would have polynomial virtual extension complexity, and would separate $\vxc$ from $\nnc$.

\bibliographystyle{plainurl}
\bibliography{VirtExtForm}

\end{document}